\documentclass{article}
\usepackage{graphicx} 
\usepackage{amsmath}
\usepackage{amsfonts}
\usepackage{amssymb}
\usepackage{amsthm}
\usepackage{natbib}
\usepackage{hyperref}
\usepackage{float}
\usepackage{caption}
\usepackage{array}
\usepackage{subcaption}
\usepackage{xcolor}
\usepackage{pifont}
\usepackage{pgfplots}
\pgfplotsset{compat=1.18}
\usepgfplotslibrary{groupplots}
\usepackage[margin=1in]{geometry}
\newtheorem{lemma}{Lemma}
\newtheorem{remark}{Remark}

\newtheorem{corollary}{Corollary}
\newtheorem{fact}{Fact}
\newtheorem{proposition}{Proposition}

\newcommand{\FDR}{\mathrm{FDR}}
\usepackage{tikz}
\usetikzlibrary{patterns}
\usetikzlibrary{positioning}
\usepackage{authblk}
\title{Conformal Inference of a Cell Population with Data-Derived Labels}
\date{}
\author{Justine Leclerc}
\author{Christof Seiler}
\affil{Department of Rheumatology, University Hospital Zurich, University of Zurich}

\begin{document}
\def\al{0.05}
\def\Z{0.1}                    
\pgfmathsetmacro{\M}{1-\al} 
\newcommand{\zones}{
  \fill[pattern=north east lines, pattern color=gray!60]
    (axis cs:0,0) -- (axis cs:1,0) -- (axis cs:1,1) -- cycle;
  \fill[pattern=north west lines, pattern color=gray!60]
    (axis cs:0,1) -- (axis cs:0.5,0.5) -- (axis cs:1,1) -- cycle;
  \fill[red!15] (axis cs:\al,\al) -- (axis cs:\al,\M) -- (axis cs:0.5,0.5) -- cycle;
  \fill[green!18]  (axis cs:0,0) -- (axis cs:\al,\al) -- (axis cs:\al,\M) -- cycle;
  \fill[orange!22] (axis cs:0,0) -- (axis cs:\al,\M) -- (axis cs:0,\M) -- cycle;
  \fill[violet!20] (axis cs:0,\M) -- (axis cs:\al,\M) -- (axis cs:0,1) -- cycle;
  \draw[very thick, green!40!black] (axis cs:0,0) -- (axis cs:\al,\M);
  \draw[very thick, red!60!black] (axis cs:\al,\al) -- (axis cs:\al,\M);
  \draw[thick, dashed] (axis cs:0,\M) -- (axis cs:\al,\M);
  \draw[densely dotted, very thick] (axis cs:0,1) -- (axis cs:0.5,0.5);
  \draw[thick] (axis cs:0,0) -- (axis cs:1,1);
}
\maketitle
\begin{abstract}
Identifying cells that share a biological state or cell type of interest underlies many questions in biomedicine, such as finding cell populations with differential expression between conditions or distinguishing malignant from non-malignant tumor cells. These target cell groups are estimated from finite samples, so their composition is sensitive to sampling variability. We consider settings where an inductive clustering procedure assigns each new cell a binary label indicating membership in the target cell group, and we quantify the uncertainty of these assignments with two conformal procedures: prediction sets and selection with false discovery rate control. Since true membership is not observable, we treat the clustering labels as noisy versions of the true labels, with a symmetric flip probability that depends on the covariates. Under this model and suitable assumptions, conformal prediction sets retain coverage of the true labels at the target level, and conformal selection satisfies finite-sample and asymptotic bounds on the false discovery rate that depend on the noise level. Semi-synthetic simulations support these results and show that label noise reduces the number of singleton prediction sets and the power of conformal selection. Finally, we apply both procedures to differential expression neighborhoods in a glioblastoma dataset.
\end{abstract}
\paragraph{Keywords} conformal prediction, noisy labels, clustering, single-cell data
\paragraph{Corresponding author} Justine Leclerc, \href{mailto:justine.leclerc@uzh.ch}{justine.leclerc@uzh.ch}

\paragraph{Funding}
This project was funded by the Digital Society Initiative of the University of Zurich.

\paragraph{Conflict of interest}
None declared.

\newpage
\section{Introduction} \label{intro}
A recurring task in cell biology is to describe a tissue as a collection of groups of similar cells. The most common groups are \emph{cell types} and, within types, \emph{subtypes} or \emph{cell states} \citep{Trapnell2015, Zeng2022}. Other groupings answer more specific questions, such as disease-related groups or technical artifacts. Once cells are grouped, one can ask how a disease, a therapy, or more generally any perturbation acts at the cellular level: which groups change in abundance, and how expression changes within each group. In oncology, cells are separated into malignant and non-malignant cells to characterize the tumor microenvironment \citep{Tirosh2016}, and malignant cells into subpopulations that describe intra-tumor heterogeneity \citep{Patel2014}. In immunology, grouping cells has led to the discovery of new immune subsets \citep{Villani2017}. Some groups are technical rather than biological: doublets, which occur when two cells are captured and profiled as a single cell, are identified and removed before downstream analysis \citep{WOLOCK2019281, McGinnis2019}. At the largest scale, reference atlases catalog the full repertoire of cell types in an organ or organism \citep{rozenblatt2017human}.

High-throughput single-cell technologies measure read counts for thousands of genes in thousands of cells, and cell groups are mostly identified from these data \citep{kiselev2019challenges}. Two routes exist. When an annotated reference is available, a supervised model can transfer its labels to new cells \citep{ergen2024consensus}. This route can only recover the types already present in the reference, and suitable references do not exist for every tissue, condition or question. The second route, which is unsupervised, groups cells by the similarity of their profiles and lets the groups be interpreted afterwards, typically through marker genes. It requires no reference and can reveal new types and states. This is the setting of clustering, and the one we consider here.

Clustering algorithms turn raw data into groups of cells based on their similarities. There is no consensus on the best method \citep{kiselev2019challenges}: each data type and question points to a different method, and no single method can satisfy every desirable property at once \citep{NIPS2002_43e4e6a6}. Three families dominate cell clustering. $K$-means and its many variants group cells around $K$ iteratively estimated centroids \citep{Zurauskiene2016pcaReduce}; they work best when clusters are compact and of similar size. Hierarchical clustering iteratively merges or splits groups of similar cells \citep{Zeisel2015CellTypes}. Community detection, often chosen for large datasets, builds a $k$-nearest-neighbor graph of the cells and identifies groups of densely connected nodes \citep{Blondel2008FastUnfolding}. This list is not exhaustive: mixture models \citep{Fraley2002}, density-based methods \citep{Petegrosso2020} and neural networks are also used.

Cluster labels are not directly observed biological entities; they are estimated from a finite sample of cells and are therefore subject to sampling variability \citep{boot_cluster_analysis}. If the experiment were repeated under identical biological conditions, random fluctuations in the data could produce different clusters and, consequently, different assignments of the same kind of cell. Two cells grouped together in one sample may be separated in another. A single assignment per cell, as returned by any clustering algorithm, hides this variability: it gives one answer where the data support several. Cluster assignments should therefore be treated not as fixed quantities but as random objects, and the analysis should report the uncertainty attached to them rather than a single assignment.

Several methods quantify this uncertainty through two complementary criteria: stability, how consistently clusters are recovered across samples of the data, and generalizability, whether the identified structure extends to unseen observations. \citet{suzuki2006pvclust} measure how often each cluster of a hierarchical clustering reappears across bootstrap samples, and \citet{boot_cluster_analysis} measure, for gene expression microarray data, how often each gene's assignment is recovered when the clustering is repeated on datasets bootstrapped from the residuals of an ANOVA model. More recently, CARVE \citep{carve} evaluates stability, with the Adjusted Rand Index \citep{ari}, and generalizability, with out-of-sample classifier accuracy, jointly across repeated subsamples, arguing that overly simple solutions tend to be very stable without offering scientific insight.

These methods diagnose how sensitive clustering results are to sampling variability. They do not directly produce a clustering that accounts for these diagnostics, let alone one with statistical guarantees with respect to the truth. Several frameworks could tackle the problem, each trading assumptions against the strength of its guarantee. The bootstrap \citep{efron1992bootstrap}, already mentioned for producing stability metrics, resamples the dataset with replacement $B$ times to obtain the sampling distribution of a statistic. In our case, this yields an interval for the conditional probability of belonging to the target population. However, coverage of the true probability is guaranteed only asymptotically and therefore does not necessarily hold in finite samples. Moreover, repeating the analysis \(B\) times for each of the typically thousands of measured genes may be computationally too expensive. Bayesian models \citep{gelman1995bayesian} return a full posterior distribution of the labels. This gives direct probability statements. BayesRare \citep{yan2026bayesrare}, for instance, uses a hierarchical mixture model to decide whether candidate clusters are rare cell types. The evidence is empirical: precision is measured on benchmark datasets. No probabilistic guarantee with respect to the truth is given. The posterior statements are only as good as the assumed model, in particular the way the prior is built. Consensus prediction combines the labels of several clustering runs under perturbations, typically repeated subsampling. A confidence score measures how stable an assignment is across runs. \citet{ergen2024consensus} apply this approach in a supervised setting to cell-type annotation. They assign labels by majority vote over eight cell-type prediction models and output uncertainty measures. The method needs an annotated reference dataset to calibrate the prediction scores. It offers no probabilistic guarantee; its uncertainty statements are heuristic and can only be evaluated as accuracy against known labels. Conformal prediction \citep{cpvovk} turns any predictive model into set-valued predictions with finite-sample coverage guarantees. It requires only exchangeability between calibration and test data. The guarantee is marginal: it holds on average over the observed data, not conditionally on a given cell. 

No framework dominates the others. We choose conformal prediction because it offers finite-sample guarantees under minimal assumptions in its standard form, and we accept that its coverage is only marginal. Its outputs answer the problem raised above directly: instead of a single label, each cell receives a set of plausible labels, or a cell is declared a member of a group only when the evidence is strong enough to control the error rate. Conformal prediction has been applied to single-cell data in a few works: to quantify uncertainty in cell-type annotation, through ontology-based prediction sets \citep{corbetta2026conformal}, conformal p-values for out-of-distribution detection \citep{lopez2025conformal}, and standard conformal classification \citep{khatri2022uncertainty}. All these works are supervised: they calibrate on cells whose labels come from an annotated reference. In clustering, no such labels exist.

Conformal prediction needs a labeled calibration set and a rule that can be evaluated on new cells. Most clustering algorithms provide neither: they are \emph{transductive}, in the sense that they return labels only for the cells they were run on, and each label depends jointly on all of these cells. Adding or removing a single cell can change the labels of the others, which can break the exchangeability that conformal prediction requires. We therefore work with \emph{inductive clustering}. An inductive clustering algorithm is fitted once on a set of cells and returns a labeling rule $\hat c$ that assigns a label to any cell, including newly observed cells. $K$-means is naturally inductive, since a new cell is assigned to its nearest centroid, and so are mixture models, through posterior membership probabilities. More generally, any transductive algorithm can be made inductive by fitting it on a subset of the cells and training a classifier on its output to label new cells.

In clustering, the ground-truth group membership $L$ is unobserved. We define it at the population level, as the group to which a cell would be assigned if the clustering could be performed on the whole population rather than on a finite sample. Let $X \in \mathbb R^d$ denote the covariates of a cell, for example its expression profile or a low-dimensional embedding of it. Instead of $L$, we only have access to the label $\tilde L$ that $\hat c$ assigns to the cell based on $X$ and, possibly, additional information or randomness. This label stands as a noisy proxy for the target of inference $L$. The impact of label noise on conformal prediction \citep{cp_noisy_labels, sesia2025adaptive,bortolotti2026} and conformal selection \citep{noisy_cs} has been studied previously, including methods for recovering guarantees with respect to clean labels. Existing corrections, however, typically require either a known noise model or access to some clean labels, neither of which is available in our setting. In addition, because $\tilde L$ is derived from $X$, the noise is instance-dependent: $\tilde L$ generally depends on $X$ even conditional on $L$ \citep{cc}. This differs from the random-flip models commonly considered in the literature and encompasses, for example, boundary-consistent noise \citep{Menon2018}, under which observations near the decision boundary are more likely to be misassigned. Section~\ref{noisylabels} discusses further related work on conformal inference under label noise. Our approach builds on existing tools: conformal prediction sets \citep{cpvovk}, conformal selection \citep{JMLR:v24:22-1176}, and past results on their behavior under label noise. We extend these tools to a setting not covered by existing theory. Specifically, we combine conformal inference with inductive clustering to quantify uncertainty in cell assignments and establish coverage and FDR bounds under instance-dependent label noise.

We restrict the general $K$-class clustering problem to $K=2$ and leave $K>2$ for future work. This restriction covers many practical problems. Examples include malignant versus non-malignant cells in a tumor biopsy and doublets versus genuine single cells, among others. In each case, a bipartition of the cells is of interest. Deciding whether a set of cells forms one homogeneous population or two distinct ones is also a common question to ask of a clustering: it underlies decisions to split or merge clusters, one of the most recurrent and difficult questions in cell classification \citep{lahnemann2020eleven}.

Our main contributions are:
\begin{enumerate}
\item We use the labels $\tilde L$ that an inductive clustering algorithm assigns to training and calibration cells as noisy surrogates of the true labels $L$, which makes conformal inference applicable on top of binary inductive clustering algorithms.
\item On this basis, we construct prediction sets for the group membership of each test cell, and a selection of the test cells that belong to the target cell group.
\item Under a symmetric, instance-dependent noise model, we establish marginal coverage for the prediction sets and FDR bounds for the selection, both with respect to the true labels $L$.
\end{enumerate}

The article is organized as follows. Section~\ref{motiv} illustrates the impact of sampling variability on clustering results. Section~\ref{methods} reviews conformal prediction and conformal selection. Section~\ref{noisylabels} presents our theoretical results, which Section~\ref{res} assesses in semi-synthetic simulations. Section~\ref{realdata} applies both procedures to differential expression (DE) neighborhoods in a multi-condition single-cell dataset. Finally, Section~\ref{sec:discussion} discusses the findings, their strengths and limitations.

\section{Motivational example} \label{motiv}
We illustrate the impact of sampling variability on clustering output using LEMUR \citep{lemur}, implemented in the R package \texttt{lemur}. We use it again in Section~\ref{realdata}.

\begin{figure}[!htbp]
\centering
\begin{subfigure}[c]{.52\linewidth}
    \centering
    \includegraphics[width=.85\linewidth]{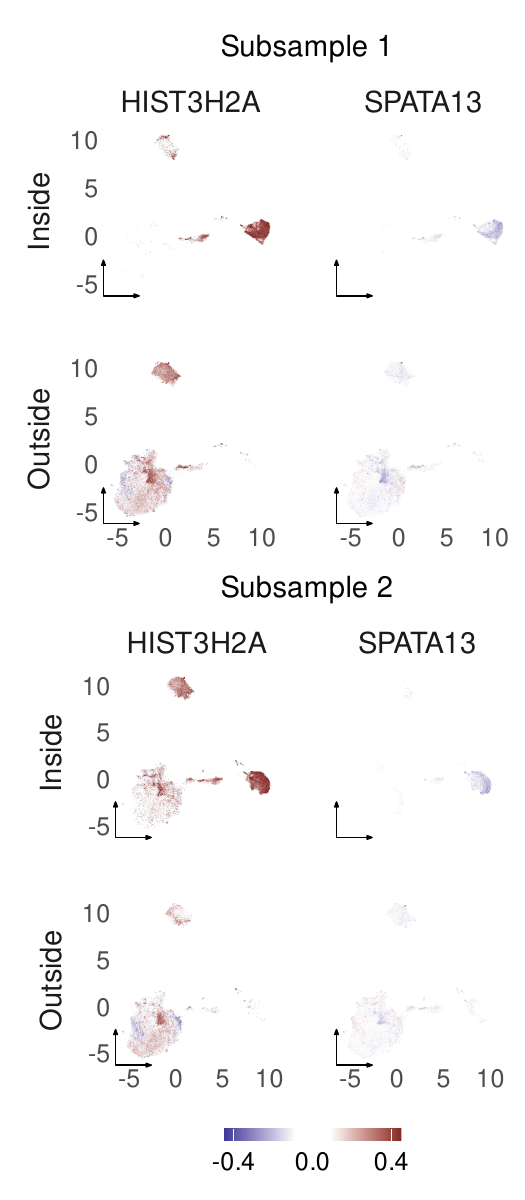}
    \subcaption{UMAPs of selected DE neighborhoods for two subsamples.}
    \label{umap_motiv_ex}
\end{subfigure}%
\hfill
\begin{minipage}[c]{.44\linewidth}
    \begin{subfigure}{\linewidth}
        \centering
        \includegraphics[width=\linewidth]{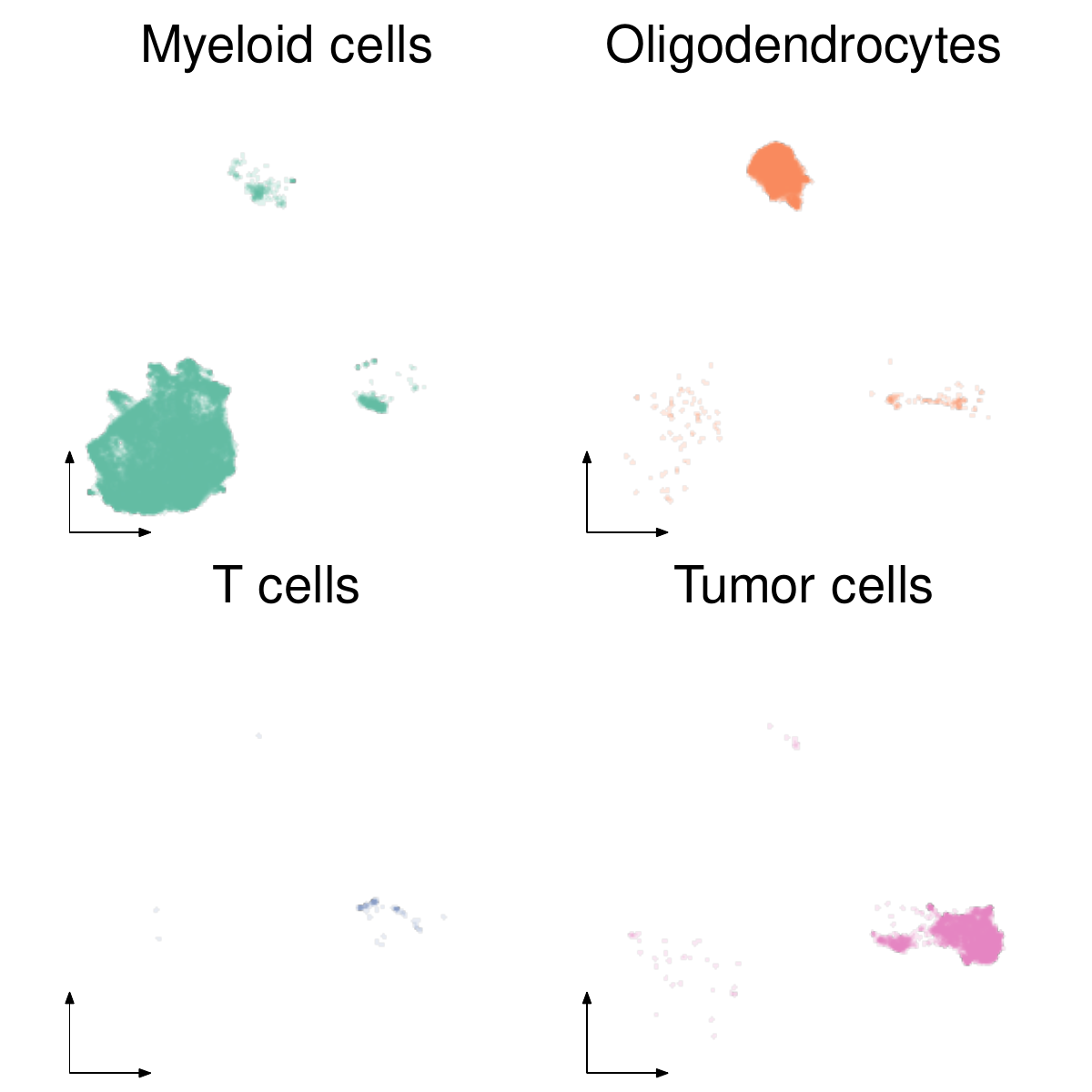}
        \subcaption{UMAP of the glioblastoma dataset \citep{gliobla} colored by annotated cell types.}
        \label{fig:celltypes}
    \end{subfigure}

    \vspace{1em}

    \begin{subfigure}{\linewidth}
        \centering
        \includegraphics[width=\linewidth]{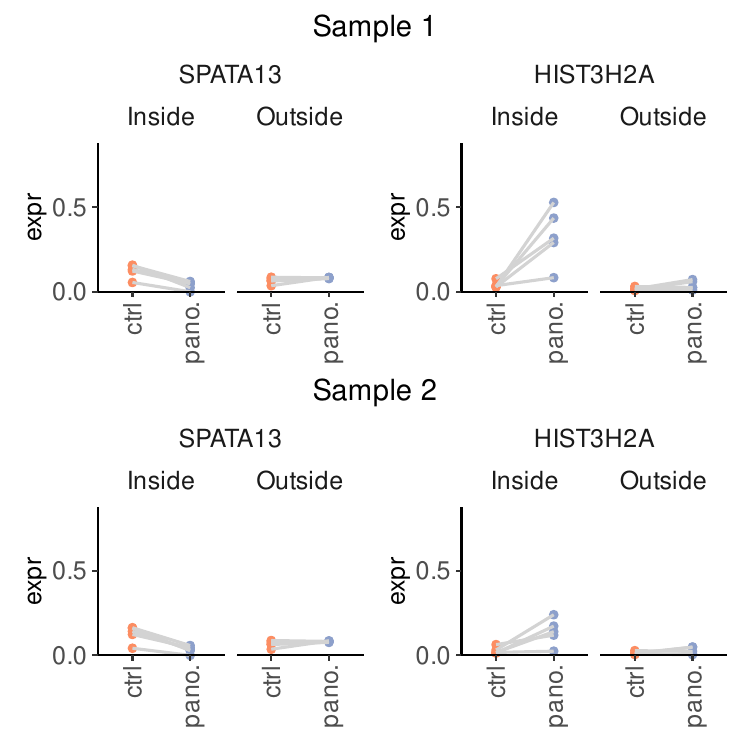}
        \subcaption{Difference in pseudobulk expression over patients across conditions, inside vs.~outside the DE neighborhood.}
        \label{pb_motiv_ex}
    \end{subfigure}
\end{minipage}
\caption{LEMUR: sampling variability affects clustering output.}
\label{fig:motiv_lemur}
\end{figure}

LEMUR performs differential expression (DE) analysis by representing cells in a low-dimensional latent space that captures both observed and unobserved sources of biological variation. For each cell, it predicts gene expression under both experimental conditions while keeping the cell's latent position and all other covariates fixed; the predicted DE effect is the difference between these two predictions. For each gene, LEMUR then identifies a neighborhood of cells lying close to each other in the latent space and with a similar predicted DE signal. Each gene thus induces a bipartition of the cells, inside or outside its DE neighborhood. This makes LEMUR a natural instance of the binary setting studied here. 
We run LEMUR on the glioblastoma single-cell RNA-sequencing dataset of \citet{gliobla}, also analyzed by \citet{lemur}. The dataset contains measurements from five patients, each observed under two conditions: a control condition and a treatment condition with panobinostat, a histone deacetylase inhibitor. After quality control, following \citet{lemur}, we restrict the analysis to the 10,000 most variable genes and 65,955 cells. Four cell types are represented, as shown in Figure~\ref{fig:celltypes}. To illustrate the impact of sampling variability on the identified DE neighborhoods, we treat the full dataset as a population from which we draw random samples without replacement. Figure~\ref{fig:motiv_lemur} presents the results obtained from two such samples, each comprising 80\% of the original cell population.

Figure~\ref{umap_motiv_ex} illustrates the LEMUR neighborhoods identified in two subsamples. For \emph{HIST3H2A}, the selected neighborhoods differ noticeably: subsample 1 selects cells annotated as tumor cells and oligodendrocytes, whereas subsample 2 additionally selects myeloid cells. This difference is also reflected in Figure~\ref{pb_motiv_ex}, where the separation in pseudobulk expression between cells inside and outside the neighborhood is larger in subsample 2. In contrast, for \emph{SPATA13}, both the selected neighborhoods and the corresponding expression patterns are similar across subsamples.

This example is purely motivational and is not intended to establish a general result about clustering stability. Rather, it illustrates how sampling variability can affect the population-level interpretation of a clustering result. For \emph{HIST3H2A}, the differentially expressed neighborhood includes a subgroup of myeloid cells in one subsample but no myeloid cells in the other. Generalizing from either clustering output alone could therefore lead to contradictory conclusions about whether myeloid cells respond to the treatment. This motivates the methods developed below, which quantify uncertainty in cluster membership and, under suitable assumptions, provide statistical guarantees for it.

\section{Background} \label{methods}

\subsection{Conformal prediction}
\label{sec:cp}

In this subsection, we introduce conformal prediction, which underlies the contributions of this paper. Conformal prediction is a distribution-free approach for constructing prediction sets with finite-sample coverage guarantees~\citep{cpvovk}. This validity holds under the mild assumption that the observations are exchangeable.

Consider exchangeable observations $\{(X_i, Y_{i})\}_{i=1}^{n} \subset \mathbb{R}^d \times \mathbb{R}$, where $X_i$ denotes a $d$-dimensional covariate vector, and $Y_i$ the corresponding response. Let $\hat{f}: \mathbb{R}^d\to\mathbb{R}$ be a prediction model fitted on a training subset of the data. The framework relies on a \emph{nonconformity score} $s : \mathbb{R}^d \times \mathbb{R} \to \mathbb{R}$, which measures the discrepancy between a response $y$ and its prediction $\hat{f}(x)$. Larger values indicate worse agreement. A common choice in regression is the absolute residual score $s(x,y)=|y-\hat{f}(x)|$, although other score functions may be used depending on the application. A separate calibration subset of size $n'<n$ is used to compute the empirical distribution of the nonconformity scores. For a chosen significance level $\alpha \in (0,1)$, the empirical quantile  
\begin{equation}
    \hat{q} = \mathrm{Quantile}\!\left(\{s(X_i, Y_i)\}_{i=1}^{n'};\;
              \frac{\lceil(n'+1)(1-\alpha)\rceil}{n'}\right) \label{cp_quantile}
\end{equation}
serves as a threshold determining which future observations are considered sufficiently conforming. For a new covariate vector $X_{\mathrm{test}}$, the prediction set
\[
    \hat{\mathcal{C}}(X_{\mathrm{test}}) = \bigl\{y : s(X_{\mathrm{test}}, y) \leq \hat{q}\bigr\}
\]
satisfies the marginal coverage guarantee
\[
    \mathbb{P}\!\bigl(Y_{\mathrm{test}} \in \hat{\mathcal{C}}(X_{\mathrm{test}})\bigr) \geq 1 - \alpha,
    \qquad \alpha \in (0,1).
\]

\subsection{Conformal prediction sets for binary classification}
\label{sec:cluster1}

We randomly partition $n$ observed cells into training, calibration, and test sets. Each cell $i$ is described by a feature vector $X_{i} \in \mathbb{R}^d$. The cell label is denoted by $L_{i} \in \{0,1\}$, where 1 indicates membership in the target cell group. On the training data, we train a classifier $\hat{\pi}(x) := \hat{\mathbb{P}}(L=1 \mid X=x)$. As nonconformity score, we consider the \textit{Homogeneous Prediction Sets} (HPS) score \citep{cpvovk},
\[
    s_\mathrm{HPS}(x, \ell) := \ell (1-\hat \pi (x))+(1-\ell)\hat \pi (x), \quad \ell \in \{0,1\},
\]
so that labels with a high predicted probability $\hat{\mathbb P}(L=\ell\mid X=x)$ obtain small scores and are therefore considered more plausible. Given a calibration set of size $n'<n$, the calibration score quantile $\hat{q}$ is defined as in Equation~\eqref{cp_quantile} for a target level $\alpha \in (0,1)$.

For a new cell with features $X_\mathrm{test}$, the conformal prediction set is
\[\hat{\mathcal{C}}(X_\mathrm{test}):=\left\{\ell \in \{0,1\}: s_\mathrm{HPS}(X_\mathrm{test},\ell)\leq \hat{q}\right\}.\] According to \citet{cpvovk,gentleintro}, under the mild assumption that the data are exchangeable, the resulting prediction sets achieve finite-sample marginal coverage:
\[
\mathbb{P}\!\left(L_\mathrm{test}\in\hat{\mathcal C}(X_\mathrm{test})\right)
\ge 1-\alpha.
\]
This states that on average, at least a proportion $1-\alpha$ of the prediction sets contain the true cluster label. This guarantee is marginal and, in particular, does not assign probability $1-\alpha$ to the label of an individual singleton set \citep{JMLR:v24:22-1176}. A label is included when its predicted probability is sufficiently large relative to what has been observed in the calibration data, i.e., when $\hat{\mathbb P}(L=\ell\mid X=x)\ge 1-\hat q$. If $\hat q<1/2$, the set is either a singleton or empty; if $\hat q\ge1/2$, it contains at least one label and may contain both. Empty sets or doubletons (the set $\{0,1\}$) therefore flag uncertain cells, reflecting, respectively, insufficient confidence in either label or an inability to distinguish between them.

\subsection{Selection with conformal p-values}
\label{sec:cluster2}
We select cells belonging to the target cell group while controlling the FDR at level $\alpha \in (0,1)$. As in Subsection~\ref{sec:cluster1}, $X_{i}$ denotes the feature vector of cell $i$ and $L_{i} \in \{0,1\}$ its cluster label. We build conformal $p$-values following \citet{JMLR:v24:22-1176}. The problem can be cast as an outlier detection task: cells in the target cell group are treated as outliers relative to the reference distribution of cells outside it. For $m<n$ new cells and $n'<n$ calibration cells, we test
\[
\mathcal{H}_{j} : L_{n'+j}=0,
\qquad j = 1, \ldots, m,
\]
where $L_{n'+j}=0$ indicates that a new cell $n'+j$ does not belong to the target cell group. Rejecting $\mathcal{H}_{j}$ thus provides evidence that the cell belongs to the target cell group. To perform this test, we define the nonconformity score of a calibration cell as
\[
s_\mathrm{clipped}(x,\ell) :=
\begin{cases}
+\infty, & \ell= 1, \\
-\hat{\pi}(x), & \ell=0.
\end{cases}
\]
For a new cell, whose label is unknown, we compute the test score as
\[
\hat{s}(x):= s_\mathrm{clipped}(x,0) = -\hat{\pi}(x).
\]

The value $+\infty$ assigned to cells inside the target cell group ensures that they are never counted among the calibration scores lying below a test score. The comparison is therefore driven only by cells outside the target cell group. A new cell with a high estimated probability $\hat{\pi}(x)$ of belonging to the target cell group receives a low score $\hat{s}(x)$ and is consequently atypical relative to this reference population. The conformal $p$-value quantifies how unusually low the score of the new cell is compared with the calibration scores. Indexing the calibration cells by $i=1,\ldots,n'$, the $p$-value of new cell $n'+j$ is
\begin{equation}
   p_{j} = \frac{
\displaystyle\sum_{i=1}^{n'} \mathbf{1}\{s_\mathrm{clipped}(X_{i},L_{i}) < \hat{s}(X_{n'+j})\}
+ U_j \Bigl(1 + \sum_{i=1}^{n'} \mathbf{1}\{s_\mathrm{clipped}(X_{i},L_{i}) =\hat{s}(X_{n'+j})\}\Bigr)
}{n' + 1}, \label{eq:conf_pval}
\end{equation}
where $U_j \sim \mathrm{Uniform}(0,1)$ are independent random variables used to break ties. A small $p$-value therefore indicates that the new cell has an unusually low score relative to the cells outside the target cell group, which is evidence that it belongs to the target cell group.

Because many cells are tested simultaneously, we adjust the $p$-values $p_{1},\ldots,p_{m}$ with the Benjamini--Hochberg procedure, obtaining adjusted $p$-values $p_{j}^{\mathrm{BH}}$. We then define the selected set as
\[
\mathcal{R} = \bigl\{j : p_{j}^{\mathrm{BH}} \leq \alpha\bigr\},
\]
and declare the cells in $\mathcal{R}$ to belong to the target cell group. If the calibration and test cells are i.i.d., then the procedure controls the FDR at level $\alpha$ \citep[Theorem~2.3]{JMLR:v24:22-1176}:
\[
\mathrm{FDR}(\mathcal{R})\leq\alpha.
\]

\section{Methods} \label{noisylabels}

\subsection{Data-derived labels as noisy labels}
The guarantees of Subsections~\ref{sec:cluster1} and~\ref{sec:cluster2} assume that the classifier is trained and calibrated on the true labels $L$, which are unobserved in practice. As described in Section~\ref{intro}, we instead use the labels $\tilde L$ produced by the labeling rule $\hat c$ of an inductive clustering algorithm as noisy proxies for $L$. Since $\tilde L$ is derived from $X$, the resulting label noise is instance-dependent.

For conformal prediction, \citet{cp_noisy_labels} show that some noise models, such as dispersive noise, preserve coverage of the true labels at the price of conservative prediction sets. \citet{sesia2025adaptive} derive a label-conditional coverage bound that holds for any noise process, and \citet{bortolotti2026} extend it to marginal coverage. Under class-dependent noise, where the noisy label is independent of the covariates given the true label, these bounds become computable and yield calibration methods that recover the target coverage with smaller sets. For conformal selection \citep{JMLR:v24:22-1176}, \citet{noisy_cs} show that contaminated responses can inflate the FDR or make the procedure conservative, depending on how the clean and contaminated score distributions compare, and correct for it by reweighting the calibration points.

These corrections require clean information: a known noise model or a small clean set \citep{sesia2025adaptive,bortolotti2026}, or a classifier trained on clean labels \citep{noisy_cs}. Our setting provides neither, as no cell has a known true label, and instance-dependent noise falls outside the class-dependent case in which the bounds of \citet{sesia2025adaptive} and \citet{bortolotti2026} are computable. We therefore identify conditions on the instance-dependent noise mechanism under which guarantees with respect to $L$ hold without any correction. Proposition~\ref{prop:coverage} follows from \citet{cp_noisy_labels}. Proposition~\ref{prop:finite} and Corollary~\ref{cor:confident_classifier} are, to our knowledge, new: unlike \citet{noisy_cs}, they apply to binary labels flipped with an instance-dependent probability, and give finite-sample as well as asymptotic FDR bounds expressed directly in terms of the noise rate.

\subsection{Assumptions and notation}
We complete the notation used throughout. Let $\mathcal{D}=\{X_i\}_{i=1}^n$ denote the observed single-cell data, where $X_i\in\mathbb{R}^d$ is the feature vector of cell $i$, and let $L_i\in\{0,1\}$ denote its unobserved true label. We assume that the pairs $(X_i,L_i)$ are i.i.d. Let $\pi(x) := \mathbb P(L=1\mid X=x)$ and $\tilde\pi(x) := \mathbb P(\tilde L=1\mid X=x)$
denote the clean and noisy oracle class probabilities.

\begin{figure}[t]
\centering
\resizebox{0.9\linewidth}{!}{%
\begin{tikzpicture}[
  font=\small,
  set/.style={draw, rounded corners=2pt, minimum width=2.6cm, minimum height=1.0cm, align=center, fill=#1},
  set/.default=white,
  proc/.style={draw, rounded corners=2pt, minimum width=3.4cm, minimum height=1.0cm, align=center, fill=gray!8},
  out/.style={draw, thick, rounded corners=2pt, minimum width=3.4cm, minimum height=1.15cm, align=center, fill=#1},
  lab/.style={font=\footnotesize, inner sep=1pt},
  apply/.style={draw, circle, thick, red!60!black, fill=red!6, inner sep=1.5pt, font=\footnotesize},
]
\node[draw, thick, minimum size=2.4cm, fill=gray!5] (D) at (0,0.6) {};
\pgfmathsetseed{7}
\foreach \i in {1,...,55}{
  \pgfmathsetmacro{\x}{1.05*rand}
  \pgfmathsetmacro{\y}{1.05*rand}
  \fill[gray!60] (\x,{0.6+\y}) circle (1.1pt);
}
\node[lab, above] at ([yshift=2pt]D.north) {All cells $\{X_i\}_{i=1}^{n}$};

\node[set=red!6]    (d1) at (3.9, 4.4)  {$\mathcal{D}_1$\\clustering fit};
\node[set=blue!8]   (d2) at (3.9, 2.0)  {$\mathcal{D}_2$\\training};
\node[set=orange!10](d3) at (3.9,-0.6)  {$\mathcal{D}_3$\\calibration};
\node[set=green!8]  (d4) at (3.9,-3.2)  {$\mathcal{D}_4$\\test};
\coordinate (split) at (1.9,0.6);
\draw[thick] (D.east) -- (split);
\foreach \t in {d1,d2,d3,d4} \draw[->, thick] (split) |- (\t.west);
\node[lab, rotate=90, above] at (1.9,2.9) {random split};

\node[proc, fill=red!6, minimum height=1.2cm] (c) at (8, 4.4)
  {Fit inductive clustering\\labeling rule $\hat c$};
\draw[->, thick] (d1.east) -- (c.west);
\node[apply] (a2) at (8, 2.0) {$\hat c$};
\node[apply] (P2) at (8,-0.6) {$\hat c$};
\draw[->, dashed, thick, red!60!black] (c.south) -- (a2.north);
\draw[->, dashed, thick, red!60!black] (a2.south) -- (P2.north);
\draw[thick] (d2.east) -- (a2.west);
\draw[thick] (d3.east) -- (P2.west);
\node[lab, red!60!black, above] at (9.0,2.0) {$\tilde L_i$};
\node[lab, red!60!black, above] at (9.0,-0.6) {$\tilde L_i$};

\node[proc] (g) at (12.0, 2.0)
  {Fit classifier $\hat\pi_{\mathrm{noisy}}$\\on $(X_i,\tilde L_i)$};
\node[proc] (s) at (12.0,-0.6) {Nonconformity scores\\$\tilde s_\mathrm{HPS}, \tilde s_\mathrm{clipped}$};
\draw[->, thick] (a2.east) -- (g.west);
\draw[->, thick] (P2.east) -- (s.west);
\draw[->, thick] (g.south) -- node[lab, right] {$\hat\pi_{\mathrm{noisy}}$} (s.north);

\node[out=violet!8] (ps) at (12.0,-2.6) {Conformal prediction sets\\$\hat{\mathcal C}_\mathrm{noisy}(X_j)\subseteq\{0,1\}$};
\node[out=teal!8]   (cs) at (12.0,-4.6) {Conformal selection\\$\mathcal{R}_\mathrm{noisy}\subseteq\mathcal{D}_4$};
\coordinate (fork) at (9.0,-3.2);
\draw[thick] (d4.east) -- node[lab, above] {$\hat\pi_{\mathrm{noisy}}(X_j)$} (fork);
\draw[->, thick] (fork) |- (ps.west);
\draw[->, thick] (fork) |- (cs.west);
\draw[->, thick] (s.east) -- ++(1,0) |- (ps.east);
\draw[->, thick] (s.east) -- ++(1,0) |- (cs.east);
\node[lab, below=1pt, align=center] at (ps.south) {$\mathbb{P}\bigl(L\in\hat{\mathcal C}_\mathrm{noisy}(X)\bigr)\ge 1-\alpha$};
\node[lab, below=1pt, align=center] at (cs.south) {Bound on $\mathrm{FDR}_\mathrm{clean}$};
\end{tikzpicture}}
\caption{Overview of the proposed approach. The cells are split at random into four disjoint sets. On $\mathcal{D}_1$, an inductive clustering algorithm is fitted; it returns a labeling rule $\hat c$ that is then applied, cell by cell, to the cells of $\mathcal{D}_2$ and $\mathcal{D}_3$, which it has not seen. The resulting label $\tilde L_i$ is a noisy version of the unobserved true label $L_i$. On $\mathcal{D}_2$, a noisy-label classifier $\hat\pi_{\mathrm{noisy}}$ of $\tilde L$ given $X$ is fitted. On the calibration set $\mathcal{D}_3$, nonconformity scores are computed from $\hat\pi_{\mathrm{noisy}}$ and $\tilde L$. On the test set $\mathcal{D}_4$, whose cells are never labeled, the scores yield either conformal prediction sets with marginal coverage of at least $1-\alpha$ (Proposition~\ref{prop:coverage}) or a conformal selection with bounded FDR (Proposition~\ref{prop:finite}), both with respect to the true labels $L$.}
\label{fig:pipeline}
\end{figure}
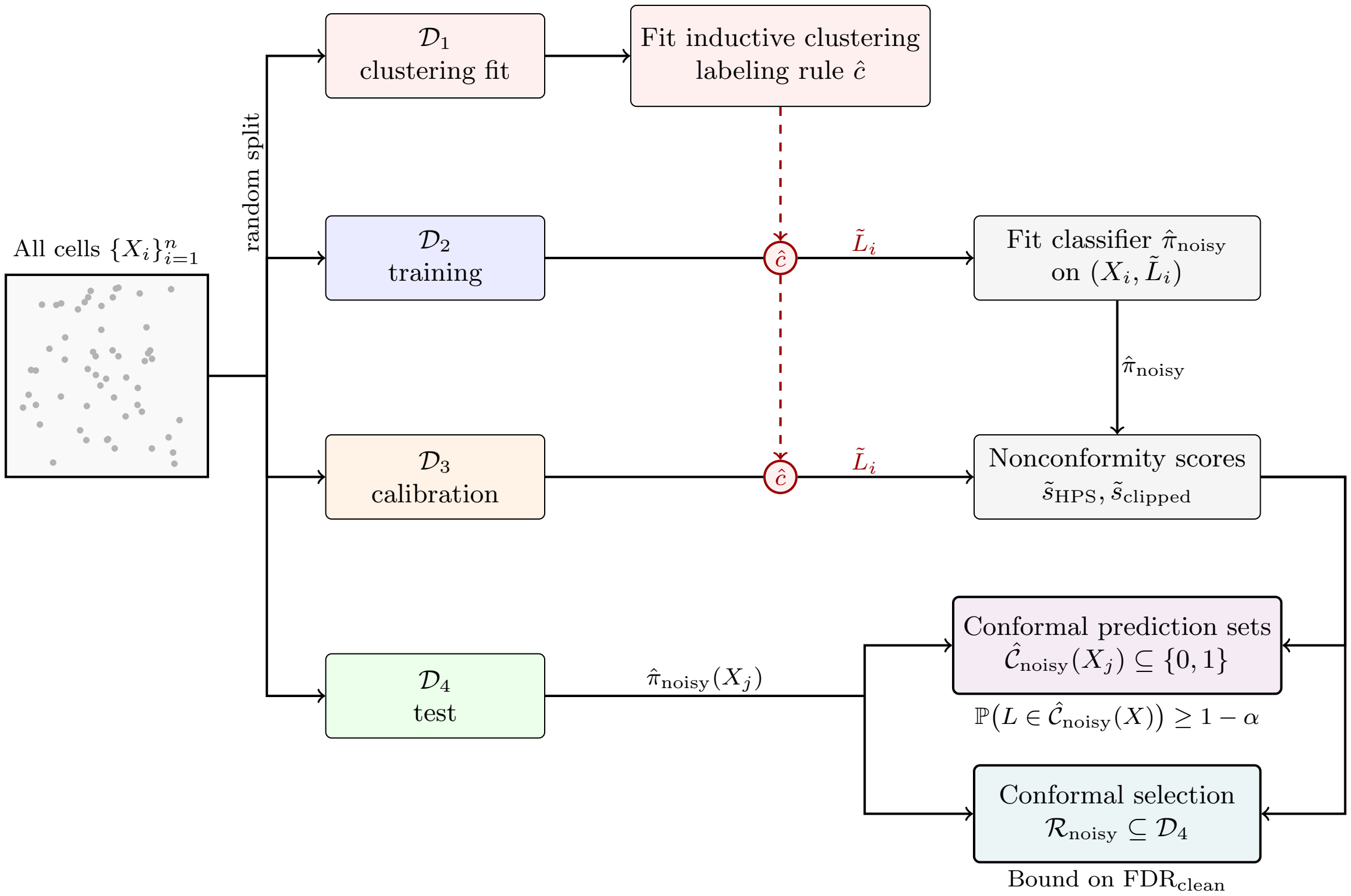

We randomly split the cells into four disjoint sets $\mathcal{D}_1,\ldots,\mathcal{D}_4$, of sizes $n_1,n_2,n'$, and $m$, independently of the data. We fit the labeling rule $\hat c$ on $\mathcal{D}_1$ and use it to obtain noisy labels $\tilde L_i$ on $\mathcal{D}_2$ and $\mathcal{D}_3$. On $\mathcal{D}_2$, these labels are used to train a noisy-label classifier $\hat\pi_{\mathrm{noisy}}$ estimating $\tilde\pi(x)$. On the calibration set $\mathcal{D}_3$, the noisy labels and predicted probabilities are combined into nonconformity scores. These scores are then used on the unlabeled test set $\mathcal{D}_4$ to construct either conformal prediction sets (Subsection~\ref{noisy_cc}) or a conformal selection (Subsection~\ref{sec:noisy_cs}). The full procedure is summarized in Figure~\ref{fig:pipeline}.

Throughout this Section, we condition on $\mathcal{D}_1 \cup \mathcal{D}_2$, so that $\hat c$ and $\hat\pi_{\mathrm{noisy}}$ are fixed. Accordingly, $\mathbb{P}$ and $\mathbb{E}$ denote probability and expectation conditional on $\mathcal{D}_1 \cup \mathcal{D}_2$, over the calibration and test cells, which are drawn independently of these sets. By construction, the following properties hold:
\begin{enumerate}
    \item[(P1)] The noisy-label classifier $\hat{\pi}_\mathrm{noisy}(x)$ is trained on data independent of the calibration and test data.
    \item[(P2)] The covariates, true labels and noisy labels $(X_i,L_i,\tilde L_i)$, $i = 1, \dots, n'+m$, are i.i.d.  
\end{enumerate}
We additionally formulate five assumptions: (A1)--(A2) are stated below, (A3) is stated in Subsection~\ref{noisy_cc} and (A4)--(A5) in Subsection~\ref{sec:noisy_cs}. Table~\ref{tab:assumptions} summarizes which of these assumptions are made in selected related works.

\paragraph{Assumptions.}
\begin{enumerate}
\item[(A1)] We assume that the unobserved true labels $L$ and the noisy labels $\tilde L$ are related as follows. Conditional on $(X, L)$,
\begin{equation*}
    \tilde L=\begin{cases}
     L & \text{with probability } 1-\varepsilon(X),\\
     1-L & \text{with probability } \varepsilon(X),
    \end{cases}
\end{equation*}
where $\varepsilon : \mathbb R^d \to (0,1)$ is a measurable function.
 
\item[(A2)] The noisy-label classifier $\hat{\pi}_\mathrm{noisy}(x)$ ranks the two classes in the same order as the noisy class probability $\tilde \pi(x)$, that is, $\hat{\pi}_\mathrm{noisy}(x) \ge 1/2 \iff \tilde \pi(x) \ge 1/2$ for all $x$.
\end{enumerate}

\begin{table}[htb]
    \centering
    \small
    \setlength{\tabcolsep}{3pt}
    \begin{tabular}{|p{3cm}|p{3cm}|p{3.3cm}|p{1cm}|p{3.3cm}|p{1cm}|}
        \hline
        & (A1) & (A2) & (A3) & (A4) & (A5) \\
        \hline
        \citet{cp_noisy_labels} (their Section~2)
        & $\sim$ uniform noise model
        & \checkmark (their Cor.~1, 2)
        & \ding{55}
        & $\sim$
        & \ding{55} \\
        \hline
        \citet{sesia2025adaptive} (their Section~2)
        & \ding{55} no assumption on the noise model
        & \ding{55}
        & \ding{55}
        & \ding{55}
        & \ding{55} \\
        \hline
        \citet{noisy_cs} (their Section~3)
        & \ding{55}  no assumption on the noise model
        & \ding{55}
        & \ding{55}
        & \ding{55}
        & \ding{55} \\
        \hline
        Our work
        & \checkmark & \checkmark & \checkmark & \checkmark & \checkmark \\
        \hline
    \end{tabular}
    \caption{Assumptions of Section~\ref{noisylabels} in the literature on conformal inference with noisy labels. \checkmark: assumed in the same form; $\sim$: assumed in a special or weaker form; \ding{55}: not assumed.}
    \label{tab:assumptions}
\end{table}
All proofs are deferred to Appendix~\ref{app:proofs}.

\subsection{Conformal prediction sets with noisy labels} \label{noisy_cc}
Split conformal prediction calibrated on the noisy labels produces a noisy prediction set $\hat{\mathcal{C}}_{\mathrm{noisy}}$. 
We consider the HPS score on the \emph{noisy labels},
\[
    \tilde s_\mathrm{HPS}(x, \tilde\ell) := \tilde\ell (1-\hat \pi_{\mathrm{noisy}} (x))+(1-\tilde\ell)\hat \pi_{\mathrm{noisy}} (x), \quad \tilde \ell \in \{0,1\}.
\]
By (P2), the calibration pairs $(X_i,\tilde L_i)$ and the test pair $(X_{\mathrm{test}},\tilde L_{\mathrm{test}})$ are exchangeable, so the standard conformal guarantee in Subsection \ref{sec:cluster1} holds for a new observation $X_{\mathrm{test}}$ with respect to the noisy label $\tilde L_{\mathrm{test}}$:
\[\mathbb{P}\left(\tilde L_{\mathrm{test}} \in \hat{\mathcal{C}}_{\mathrm{noisy}}(X_{\mathrm{test}})\right) \geq 1-\alpha.\]
The target is however the coverage of the true label $L_\mathrm{test}$ by the noisy prediction set $\hat{\mathcal{C}}_{\mathrm{noisy}}$:
\[\mathbb{P}\left(L_{\mathrm{test}} \in \hat{\mathcal{C}}_{\mathrm{noisy}}(X_{\mathrm{test}})\right) \geq 1-\alpha.\]

\begin{enumerate}
\item[(A3)] For all $x \in \mathbb R^d$, $0<\varepsilon(x)<1/2$.
\end{enumerate}

\begin{proposition}\label{prop:coverage}
Under assumptions (P1)--(P2) and (A1)--(A3), the prediction set $\hat{\mathcal{C}}_{\mathrm{noisy}}(X_{\mathrm{test}})$ for a new observation, constructed as described in Figure~\ref{fig:pipeline} with HPS score $\tilde s_\mathrm{HPS}$, satisfies
\[
1-\alpha \leq \mathbb{P}\left(L_{\mathrm{test}} \in \hat{\mathcal{C}}_{\mathrm{noisy}}(X_{\mathrm{test}})\right)
\leq 1-\alpha + \frac{1}{n'+1}+\mathbb E\left[\varepsilon(X_{\mathrm{test}})\right].
\]
\end{proposition}

The lower bound is the main result: under (A1)--(A3), the prediction sets retain the nominal coverage $1-\alpha$ for the unobserved true labels. The upper bound quantifies overcoverage, which is at most approximately $\mathbb E[\varepsilon(X_{\mathrm{test}})]$ when $n'$ is large, as is typically the case in single-cell applications. If $\mathbb E[\varepsilon(X_{\mathrm{test}})]+1/(n'+1)\ge\alpha$, this bound becomes uninformative.

Moreover, by (A1), the noisy class probability $\tilde\pi(x)$ contracts toward $1/2$ as $\varepsilon(x)$ approaches $1/2$ (Equation~\eqref{eq:key}); for a consistent noisy-label classifier, so do the HPS scores. Increasing noise therefore drives $\hat q$ and the test scores toward $1/2$, so that prediction sets increasingly contain both labels. Under the assumptions of Proposition~\ref{prop:coverage}, coverage is thus preserved as noise increases, but at the cost of less informative prediction sets.

\subsection{Conformal selection with noisy labels} \label{sec:noisy_cs}
When calibrated on the noisy labels $\tilde L$, the conformal selection procedure introduced in Subsection \ref{sec:cluster2} yields conformal p-values based on the noisy counterparts of the nonconformity scores. For $j \in \{1,\ldots,m\}$,
\begin{equation}
    \tilde p_{j} = \frac{
\displaystyle\sum_{i=1}^{n'} \mathbf{1}\{\tilde s_\mathrm{clipped}(X_{i},\tilde L_{i}) < -\hat \pi_{\mathrm{noisy}}(X_{n'+j})\}
+ U_j \Bigl(1 + \sum_{i=1}^{n'} \mathbf{1}\{\tilde s_\mathrm{clipped}(X_{i},\tilde L_{i}) =-\hat \pi_{\mathrm{noisy}}(X_{n'+j})\}\Bigr)
}{n' + 1}, \label{eq:noisy_p}
\end{equation}
where \[
\tilde s_\mathrm{clipped}(x,\tilde \ell) :=
\begin{cases}
+\infty, & \tilde \ell= 1, \\
-\hat{\pi}_\mathrm{noisy}(x), & \tilde \ell=0.
\end{cases}
\] is the noisy clipped score. 
By \citet[Theorem~2.3]{JMLR:v24:22-1176}, applying the Benjamini--Hochberg (BH) procedure at level $\alpha$ to the $p$-values in \eqref{eq:noisy_p} produces a selection set $\mathcal R_{\mathrm{noisy}}$ that controls the FDR at level $\alpha$ with respect to the \emph{noisy labels}. We write
\[\FDR_\mathrm{clean} := \sum_{j=1}^m\mathbb E\Biggl[\frac{\mathbf{1}\{j\in \mathcal{R}_\mathrm{noisy},\, L_{n'+j}=0\}}{\max(1,|\mathcal{R}_\mathrm{noisy}|)}\Biggr]\]
for the FDR of the noisy procedure with respect to the true labels.
Proposition~\ref{prop:finite} bounds $\FDR_\mathrm{clean}$ under suitable assumptions; depending on the noise range, the bound lies below or above $\alpha$.

\begin{enumerate}
\item[(A4)] There exist $\varepsilon_+, \varepsilon_- \in (0,1)$ such that $\varepsilon_++\varepsilon_-<1$, and for all $x \in \mathbb R^d$, $\varepsilon_-\leq\varepsilon(x)\le \varepsilon_+$.
\item[(A5)] Let $(X, \tilde L)$ denote a test cell. There exists a cutoff $t_0 \in [0,1]$ such that the event $A := \{\hat\pi_{\mathrm{noisy}}(X) \ge t_0\}$ satisfies $\mathbb{P}(A) > 0$ and $\mathbb{P}(\tilde L = 0 \mid A) < \alpha$.
\end{enumerate}

\begin{remark}[Fulfillment of (A5)]\label{rem:a5fail}
Assume (A1) and (A4). If $\varepsilon_-\ge\alpha$, (A5) fails for every cutoff and every noisy-label classifier. A sufficient condition is $\mathbb E[\varepsilon(X)\mid A]+\mathbb P(L=0\mid A)<\alpha$. Appendix~\ref{app:figs} gives a graphical illustration.
\end{remark}

\begin{proposition}\label{prop:finite}
Let $\alpha\in(0,1)$ denote the target level of the BH procedure on the noisy labels. Assume (A1), (P1), (P2), and (A4). Then,
\begin{equation}
    \FDR_\mathrm{clean}  \le \frac{\alpha-\varepsilon_-\,\mathbb P(\mathcal{R}_\mathrm{noisy}\neq\emptyset)}{1-2\bar\varepsilon}, \quad \bar\varepsilon:=\frac{\varepsilon_-+\varepsilon_+}{2}.
    \label{eq:finite}
\end{equation}
If, in addition, (A5) holds, then
\begin{equation}
    \limsup_{n',m\to\infty}\FDR_\mathrm{clean} \le \frac{\alpha-\varepsilon_-} {1-2\bar\varepsilon}.
    \label{eq:asymp}
\end{equation}
\end{proposition}

\begin{corollary}\label{cor:confident_classifier}
    Assume (A1), (P1), (P2). Then,
    \begin{align*}
        \FDR_\mathrm{clean} &\leq \alpha-\sum_{j=1}^m\mathbb E\Biggl[\frac{\mathbf{1}\{j\in \mathcal{R}_\mathrm{noisy}\}\cdot\varepsilon(X_{n'+j})\bigl(2\pi(X_{n'+j})-1\bigr)}{\max(1,|\mathcal{R}_\mathrm{noisy}|)}\Biggr].
    \end{align*}
\end{corollary}

\begin{remark}
Corollary~\ref{cor:confident_classifier} requires neither (A4) nor (A5). Its correction term is the expected average, over the selected cells, of $\varepsilon(x)\,(2\pi(x)-1)$. If selected cells with $\pi(x)>\tfrac12$ dominate this sum, the term is positive and the bound lies below $\alpha$; if selected cells with $\pi(x)<\tfrac12$ dominate, it is negative and the bound may exceed $\alpha$. Higher noise rates and larger deviations of $\pi(x)$ from $\tfrac12$ accentuate either effect.
\end{remark}

\begin{figure}[ht]
  \centering
  \resizebox{\textwidth}{!}{%
\begin{tikzpicture}
\begin{axis}[name=full, width=9.5cm, height=9.5cm,
  xmin=0, xmax=1, ymin=0, ymax=1, axis lines=left, axis on top, enlargelimits=false,
  xlabel={$\varepsilon_-$}, ylabel={$\varepsilon_+$},
  xtick={0,\al,0.25,0.5,0.75,1}, xticklabels={$0$,$\alpha$,$0.25$,$0.5$,$0.75$,$1$},
  ytick={0,0.25,0.5,0.75,\M}, yticklabels={$0$,$0.25$,$0.5$,$0.75$,$1-\alpha$},
  tick label style={font=\small}, label style={font=\small},
  title={\small (a) $\alpha=\al$}]
  \zones
  \draw[blue!60!black, thick] (axis cs:0,0) rectangle (axis cs:\Z,1);
  \node[font=\scriptsize, blue!60!black, anchor=west] at (axis cs:\Z,0.32) {zoom (b)};
  \node[font=\small, red!50!black] at (axis cs:0.25,0.55) {\textbf{(A5) fails}};
  \node[font=\small, gray!30!black, fill=white, inner sep=2pt, align=center] at (axis cs:0.55,0.83)
    {$\varepsilon_-+\varepsilon_+\ge1$};
  \node[font=\small, gray!30!black, fill=white, inner sep=2pt] at (axis cs:0.68,0.2)
    {$\varepsilon_->\varepsilon_+$};
  \node[font=\scriptsize, rotate=-45, fill=white, inner sep=1pt] at (axis cs:0.27,0.77)
    {$\varepsilon_-+\varepsilon_+=1$};
  \node[font=\scriptsize, rotate=45, fill=white, inner sep=1pt] at (axis cs:0.30,0.27)
    {homogeneous noise: $\varepsilon_-=\varepsilon_+$};
\end{axis}

\begin{axis}[at={(full.east)}, anchor=west, xshift=1.6cm, width=7cm, height=9.5cm,
  xmin=0, xmax=\Z, ymin=0, ymax=1, axis lines=left, axis on top, enlargelimits=false,
  xlabel={$\varepsilon_-$}, ylabel={$\varepsilon_+$},
  xtick={0,0.025,\al,0.075,\Z}, xticklabels={$0$,$0.025$,$\alpha$,$0.075$,$0.1$},
  ytick={0,0.25,0.5,0.75,\M}, yticklabels={$0$,$0.25$,$0.5$,$0.75$,$1-\alpha$},
  scaled x ticks=false, tick label style={font=\small}, label style={font=\small},
  axis line style={blue!60!black},
  title={\small (b) Zoom on $\varepsilon_-\in[0,2\alpha]$}]
  \zones
  \foreach \cc in {0.25,0.5,0.75,1.25,2,4} {
    \pgfmathsetmacro{\ka}{1-1/\cc}
    \pgfmathsetmacro{\kb}{1/(\cc*\al)-1}
    \pgfmathsetmacro{\xs}{\ka>=0 ? 0 : -\ka/(\kb-1)}
    \pgfmathsetmacro{\ys}{\ka>=0 ? \ka : \xs}
    \edef\temp{\noexpand\draw[gray!70!black, thin] (axis cs:\xs,\ys) -- (axis cs:\al,\M)
      node[pos=0.25, sloped, above, font=\noexpand\scriptsize, inner sep=1pt] {$\cc\noexpand\,\noexpand\alpha$};}
    \temp
  }
  \fill (axis cs:\al,\M) circle (1.5pt);
  \node[font=\small, orange!50!black, fill=orange!22] at (axis cs:0.017,0.73) {\textbf{inflated}};
  \node[font=\small, green!30!black, fill=green!18, inner sep=1pt] at (axis cs:0.028,0.1)
    {\textbf{conservative}};
  \node[font=\small, red!50!black] at (axis cs:0.075,0.6) {\textbf{(A5) fails}};
  \node[font=\scriptsize, violet!60!black, anchor=north, inner sep=1pt]
    at (axis cs:0.008,0.99) {\bfseries{$\alpha'\ge 1$}};
  \node[font=\scriptsize, gray!30!black, fill=white, inner sep=1pt] at (axis cs:0.08,0.96)
    {$\varepsilon_-+\varepsilon_+\ge1$};
  \path (axis cs:0,0) -- (axis cs:\al,\M)
    node[pos=0.12, sloped, above, font=\scriptsize, green!30!black, inner sep=1pt] {$\alpha'=\alpha$};
\end{axis}
\end{tikzpicture}%
}
  \caption{Phase diagram of the asymptotic bound $\alpha' := (\alpha-\varepsilon_-)/(1-2\bar\varepsilon)$ of Equation~\eqref{eq:asymp}, for $\alpha = 0.05$. The region $\varepsilon_- > \varepsilon_+$ is infeasible by definition, and the region $\varepsilon_- + \varepsilon_+ \ge 1$ is excluded by (A4). In the red-colored region, $\varepsilon_- \ge \alpha$, so that (A5) fails (Remark~\ref{rem:a5fail}); elsewhere it may hold. The grey lines in panel~(b) are the level lines $\alpha' = c\,\alpha$.}
  \label{fig:phase}
\end{figure}
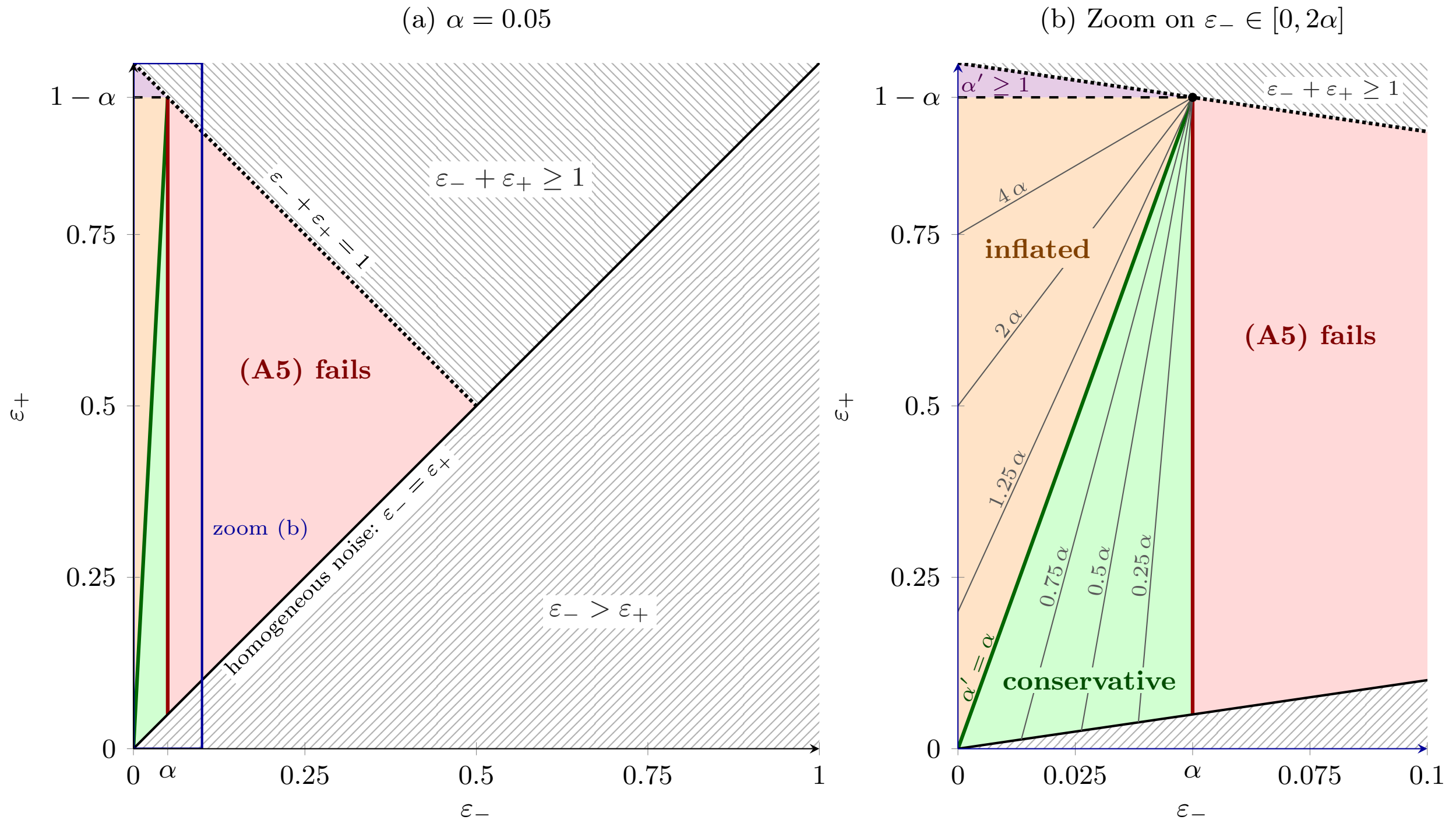

Figure~\ref{fig:phase} illustrates the regimes of the asymptotic bound \eqref{eq:asymp} in the $(\varepsilon_-,\varepsilon_+)$ plane for $\alpha=0.05$. Several cases are possible.
\begin{itemize}
    \item \emph{$\varepsilon_-<\alpha$ and $\varepsilon_+<1-\alpha$: (A5) may hold}. When it does, the bound lies below $\alpha$ when $\varepsilon_+\le \frac{1-\alpha}{\alpha}\varepsilon_-$, and exceeds $\alpha$ otherwise, corresponding to more heterogeneous noise. Its ratio to $\alpha$ is at most $1/(1-\varepsilon_+)$.
    \item \emph{$\varepsilon_+\ge1-\alpha$}: the bound is at least one and therefore uninformative.
    \item \emph{$\varepsilon_-\ge\alpha$: (A5) fails}. The asymptotic result does not apply (Remark~\ref{rem:a5fail}), while the finite-sample bound \eqref{eq:finite} remains valid.
\end{itemize}

Under homogeneous noise, i.e. $\varepsilon_-=\varepsilon_+=\varepsilon$, the asymptotic bound reduces to $(\alpha-\varepsilon)/(1-2\varepsilon)$. For $\varepsilon<\alpha<1/2$, it is below $\alpha$, and decreases to $0$ as $\varepsilon \to \alpha$. For $\varepsilon \ge \alpha$, (A5) fails and the asymptotic bound does not apply.

\section{Simulations} \label{res}
We evaluate the theoretical results of Section~\ref{noisylabels} through semi-synthetic simulations.

\subsection{Data-generating mechanism} \label{sim_setup}
We generate semi-synthetic datasets from the glioblastoma dataset of Section~\ref{motiv}. Starting from the preprocessed data, we remove low-quality cells, retain the 500 most highly variable genes, and restrict the analysis to the control condition, which leaves 53,955 cells. As in Section~\ref{motiv}, we treat these cells as a population from which samples are drawn, and we define the ground truth at the population level. We embed the cells into 50 dimensions using principal component analysis (PCA) and partition the embedding into $K\in\{2,10,20\}$ clusters using $k$-means. Larger values of $K$ make the clustering problem harder, as clusters become smaller and more similar to each other. For each gene $g$, one of the $K$ clusters is chosen at random as the target cell group: cells in this cluster receive the true label $L_{g,i}=1$, and all other cells receive $L_{g,i}=0$.

In each of 50 replications, we sample 15,000 cells with replacement from the population, so that the sampled cells are i.i.d., and split them into training (25\%), calibration (25\%), and test (50\%) sets. Rather than estimating a labeling rule on an additional sample, we generate the noisy labels directly from the true labels. This allows us to control the amount and structure of the clustering error. Each true label is flipped with a probability that depends on the cell's covariates only:
\[
\tilde L_{g,i}=\begin{cases}
L_{g,i} & \text{with probability } 1-\varepsilon(X_i),\\
1-L_{g,i} & \text{with probability } \varepsilon(X_i),
\end{cases}
\qquad
\varepsilon(X)=\varepsilon_-+(\varepsilon_+-\varepsilon_-)\,u(X),
\]
where
\[
u(X)=\min\left\{1,\max\left\{0,\frac{q^{\mathrm{hi}}-X^{(1)}}{q^{\mathrm{hi}}-q^{\mathrm{lo}}}\right\}\right\}.
\]
Here, $q^{\mathrm{lo}}$ and $q^{\mathrm{hi}}$ are the 5\% and 95\% quantiles of the first principal component $X^{(1)}$, computed on the training cells of each replication and then held fixed. The flip probability thus decreases linearly in $X^{(1)}$ from $\varepsilon_+$ to $\varepsilon_-$. Flips are drawn independently across cells and genes, and $\varepsilon$ is the same for all genes. Since the flip probability depends on the covariates but not on the true label, this mechanism satisfies the symmetric noise model (A1) by construction, and (A4) holds with bounds $\varepsilon_-$ and $\varepsilon_+$.

We consider \emph{homogeneous} noise, with $\varepsilon_-=\varepsilon_+=\varepsilon$, and \emph{heterogeneous} noise, with $\delta:=\varepsilon_+-\varepsilon_->0$. Homogeneous noise shows the effect of the overall noise level, and heterogeneous noise additionally captures variation of the noise across cells. The case $\varepsilon=0$ serves as the clean-label reference, covered by the results of Section~\ref{methods}. The scenarios are summarized in Table~\ref{tab:scenarios}.

\begin{table}[htb]
\centering
\small
\begin{tabular}{|l|c|}
\hline
Noise & $(\varepsilon_-,\varepsilon_+)$ \\
\hline
Homogeneous & $\varepsilon\in\{0,0.01,0.02,\dots,0.2\}$ \\
\hline
Heterogeneous & $(0.01,\varepsilon_+)$, $\varepsilon_+\in\{0.02,0.03,\dots,0.8\}$ \\
              & $(0.06,\varepsilon_+)$, $\varepsilon_+\in\{0.07,0.08,\dots,0.85\}$ \\
\hline
\end{tabular}
\caption{Noise scenarios, each evaluated for $K\in\{2,10,20\}$.}
\label{tab:scenarios}
\end{table}

The noisy-label classifier is a logistic regression of the noisy label on the PCA coordinates, computed on the training cells. Both conformal procedures are run at level $\alpha=0.05$. Assumptions (A2) and (A5) are not enforced by design, and we assess (A5) empirically in Subsection \ref{semi-synth-cs}.

Within each replication, the metrics are averaged over genes for each scenario and each $K$. In all figures, curves show the mean over the 50 replications, and bands show $\pm$ one standard deviation.

\subsection{Conformal prediction sets} \label{semi-synth-cc}
\begin{figure}[htb]
  \centering
  \includegraphics[width=\linewidth]{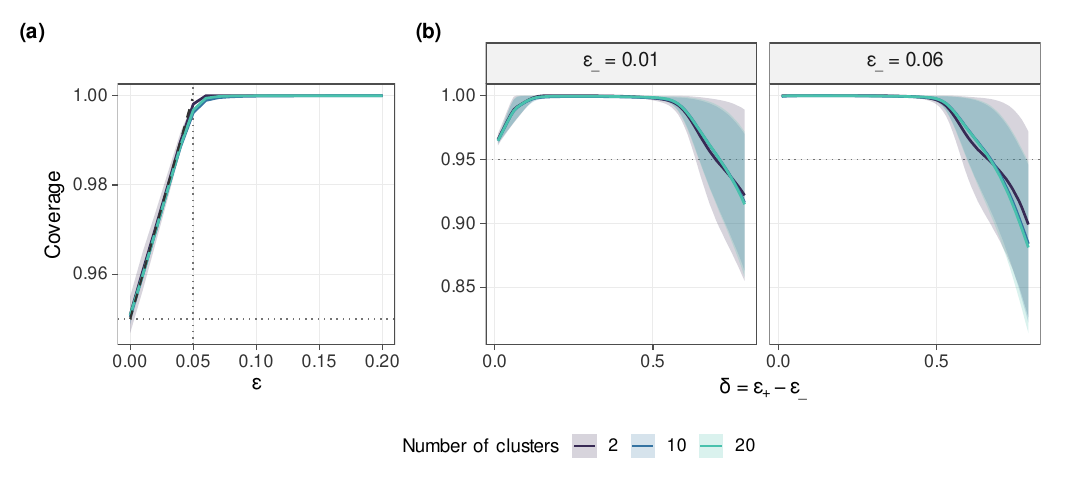}
\caption{Coverage of conformal prediction sets under (a)~homogeneous label noise, against the noise rate $\varepsilon$, and (b)~heterogeneous label noise, against $\delta$, for $\varepsilon_- \in \{0.01, 0.06\}$. Dotted horizontal line: target level $1-\alpha$. Dashed line: approximate upper bound $1-\alpha+\varepsilon$ of Proposition~\ref{prop:coverage}, which exceeds one beyond the dotted vertical line $\varepsilon = \alpha$. Bands: mean $\pm$ one standard deviation across replications.}
  \label{fig:cc_coverage}
\end{figure}

We evaluate conformal prediction sets by their marginal coverage with respect to the true labels, and by the size of the sets.
Under homogeneous noise (Figure~\ref{fig:cc_coverage}a), coverage remains above the target level $1-\alpha=0.95$ for all values of $\varepsilon$ and $K$. It increases with  $\mathbb E[\varepsilon(X)]=\varepsilon$, consistent with the upper bound of Proposition \ref{prop:coverage}, which allows coverage to rise. The coverage reaches 1 at $\varepsilon\approx\alpha$, and beyond this point, where the theoretical approximate upper bound $1-\alpha+\varepsilon$ exceeds 1, the observed coverage plateaus at 1. In this setting, the value of $K$ has no noticeable effect on coverage.

\begin{figure}[htb]
  \centering
\includegraphics[width=\linewidth]{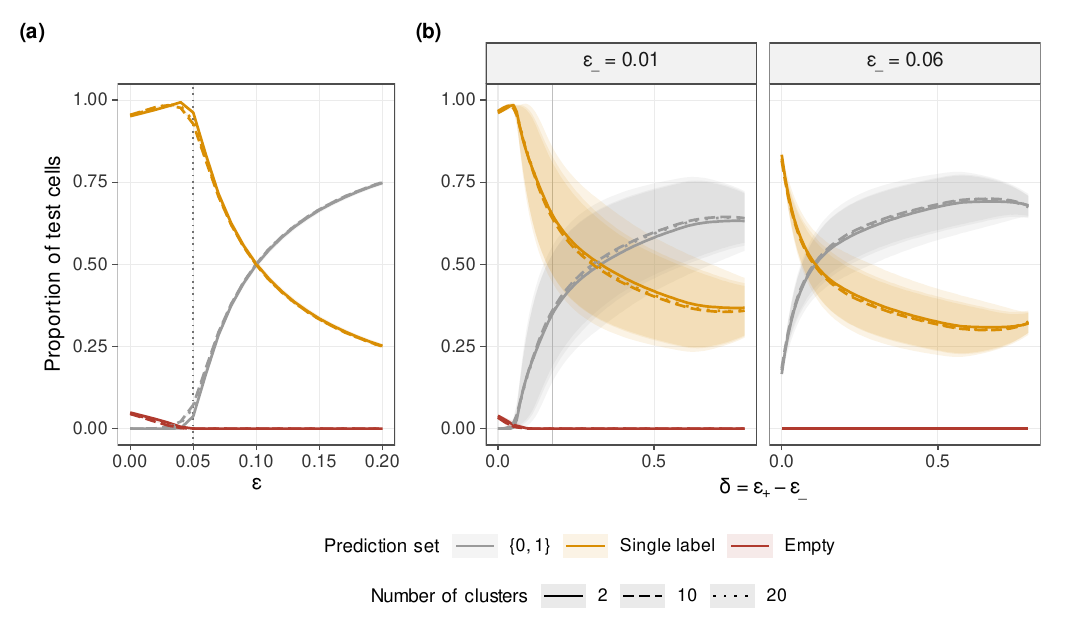}
\caption{Composition of conformal prediction sets under (a)~homogeneous label noise, against the noise rate $\varepsilon$, and (b)~heterogeneous label noise, against $\delta$, for $\varepsilon_- \in \{0.01, 0.06\}$: proportion of test cells receiving a doubleton, a single label, or the empty set. Dotted vertical line: $\varepsilon = \alpha$. Bands: mean $\pm$ one standard deviation across replications.}
  \label{fig:sets}
\end{figure}

The corresponding set compositions (Figure~\ref{fig:sets}a) show that this excess coverage comes at the cost of less informative prediction sets. As $\varepsilon$ increases, empty sets disappear ($\varepsilon>\alpha$) and the proportion of doubletons increases, reaching about 50\% at $\varepsilon=0.10=2\alpha$ and 75\% at $\varepsilon=0.20=4\alpha$. This trend is again similar across values of $K$.

Under heterogeneous noise, coverage follows the same qualitative trend as long as (A3) holds (Figure~\ref{fig:cc_coverage}b): it increases toward 1 with the noise level and is higher for larger baseline noise $\varepsilon_-$. Likewise, the proportion of doubletons increases with $\delta$ but remains below 75\%. However, the results exhibit greater variability in this setting, as reflected by the wider uncertainty bands. 

When (A3) is violated, coverage drops for all values of $K$. The drop starts at a smaller $\delta$ for $\varepsilon_-=0.06$, since $\varepsilon_+=\varepsilon_-+\delta$ reaches $1/2$ at $\delta=1/2-\varepsilon_-$. It then grows with $\delta$, as only cells with $\varepsilon(X)>1/2$ are affected and their share increases. For these cells, $\tilde\pi(x)$ lies on the opposite side of $1/2$ from $\pi(x)$ by Equation~\eqref{eq:key}, so the noisy-label classifier tends to assign them the wrong label with confidence. Since doubletons always contain the true label, and empty sets no longer occur at these noise levels (Figure~\ref{fig:sets}b), the loss of coverage arises from incorrect singleton sets.

Overall, these simulations support the theoretical results of Subsection~\ref{noisy_cc}: the homogeneous setting illustrates the effect of the overall noise level, while the heterogeneous setting is consistent with the guarantees under instance-dependent noise and illustrates the drop in coverage when (A3) fails.

\subsection{Conformal selection} \label{semi-synth-cs}
We evaluate conformal selection by its FDR with respect to the true labels, bounded by Proposition~\ref{prop:finite}, and by its true positive rate (TPR), the proportion of target cells that are selected, which we study empirically.

\begin{figure}[htb]
\centering
\includegraphics[width=\linewidth]{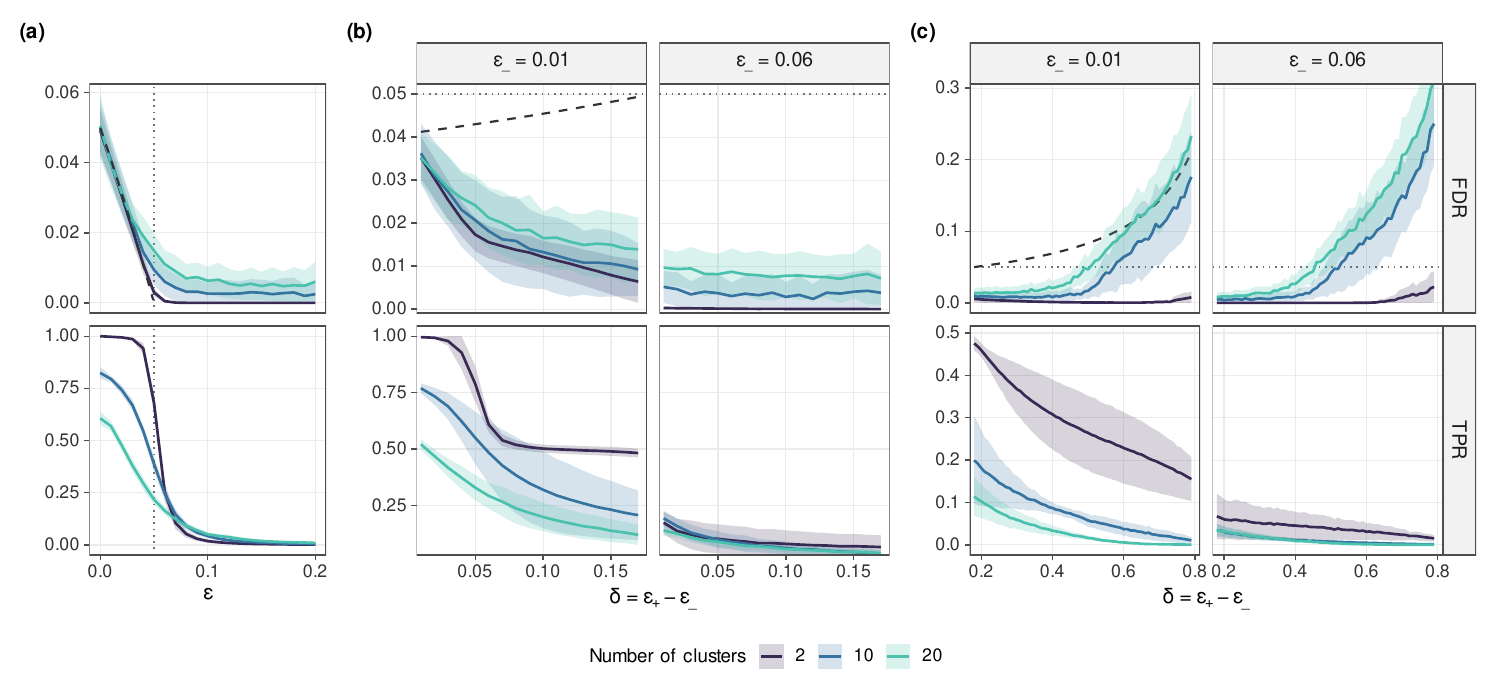}
\caption{Conformal selection under label noise: FDR (top row) and TPR (bottom row) under (a)~homogeneous noise, against $\varepsilon$, and (b, c)~heterogeneous noise, against $\delta$, with $\varepsilon_-=0.01$ (left columns) and $\varepsilon_-=0.06$ (right columns). Panels (b) and (c) split the range of $\delta$ according to the regime of $\varepsilon_-=0.01$: conservative in (b) ($\varepsilon_+\le(1-\alpha)\varepsilon_-/\alpha$) and inflated in (c). Curves for $\varepsilon_-=0.06$, for which (A5) fails, are shown over the same ranges of $\delta$. Dashed lines: asymptotic bound of Equation~\eqref{eq:asymp}, where it applies. Dotted lines: $\varepsilon=\alpha$ in (a), nominal level $\alpha$ in (b) and (c). Bands: mean $\pm$ one standard deviation across replications.}
\label{fig:fdr_tpr_cs}
\end{figure}

\begin{figure}[ht!]
\centering
\includegraphics[width=.8\linewidth]{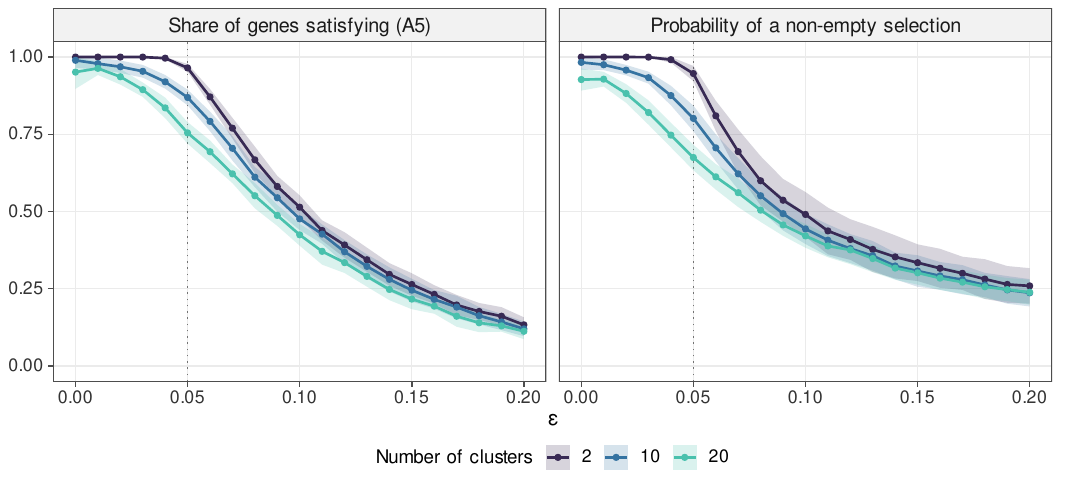}
\caption{Empirical check of (A5) under homogeneous label noise. Left: share of genes satisfying the check. Right: probability of a non-empty selection. Both are shown against $\varepsilon$, for $K=2$, 10 and 20 clusters. Dotted vertical line: $\varepsilon=\alpha$. Bands: mean $\pm$ one standard deviation across replications.}
\label{fig:a5_share}
\end{figure}

Under homogeneous noise, the mean FDR remains below $\alpha=0.05$ for all $\varepsilon$ and $K$ (Figure~\ref{fig:fdr_tpr_cs}a, top). For $\varepsilon<\alpha$, it is close to the asymptotic bound~\eqref{eq:asymp}; as $\varepsilon$ approaches $\alpha$, it departs from the bound and varies more across replications for $K=10$ and $K=20$. This coincides with a decrease in the share of genes for which (A5) holds and in the probability of a non-empty selection (Figure~\ref{fig:a5_share}). Since (A5) is a population-level condition, we estimate it on the calibration data of each gene: we order the calibration cells by decreasing $\hat\pi_{\mathrm{noisy}}(X_i)$, compute for each $k\ge10$ the proportion of cells with $\tilde L_i=0$ among the top $k$, the empirical counterpart of $\mathbb P(\tilde L=0\mid\hat\pi_{\mathrm{noisy}}(X)\ge t_0)$ with $t_0$ the $k$-th largest score, and consider (A5) satisfied if this proportion falls below $\alpha$ for at least one $k$. As a finite-sample estimate, this check may pass even when (A5) fails in the population, which explains why the share of genes satisfying it decreases gradually rather than dropping to zero for $\varepsilon\ge\alpha$. When (A5) fails, only the finite-sample bound~\eqref{eq:finite} applies. Since $\FDR_\mathrm{clean}\ge0$, it implies, under homogeneous noise, $\mathbb P(\mathcal R_\mathrm{noisy}\neq\emptyset)\le\alpha/\varepsilon$ ($\le \alpha/\varepsilon_-$ in general), so that selections are increasingly often empty as $\varepsilon$ grows relative to $\alpha$, as observed.

The TPR decreases with clustering difficulty (Figure~\ref{fig:fdr_tpr_cs}a, bottom): at $\varepsilon=0.02$, it is approximately 1 for $K=2$ and 0.3 for $K=20$. As $\varepsilon$ increases, the TPR approaches zero for all $K$, as noise becomes the dominant source of difficulty.

Under heterogeneous noise with $\varepsilon_-=0.01$, the simulations recover the two regimes of Figure~\ref{fig:phase}. For $\varepsilon_+\le(1-\alpha)\varepsilon_-/\alpha$, the FDR remains below the asymptotic bound~\eqref{eq:asymp} and decreases with $\delta$ (Figure~\ref{fig:fdr_tpr_cs}b, top left); beyond this threshold, it increases with $\delta$ and approaches the bound for larger $K$ (Figure~\ref{fig:fdr_tpr_cs}c, top left). The threshold thus also approximately separates two empirical behaviors not captured by Proposition~\ref{prop:finite}: decreasing versus increasing FDR with $\delta$. In both regimes, the TPR decreases with noise and is lower for larger $K$ (bottom left).

The FDR nevertheless departs from the asymptotic bound in some settings, for two reasons. First, because (A5) is not enforced, it may fail for some genes even when $\varepsilon_-<\alpha$ (Remark~\ref{rem:a5fail}); for these genes, as mentioned earlier, only the finite-sample bound applies, and selections are more often empty, as reflected by the low and decreasing FDR and TPR for $K=10$ and $K=20$ at small $\delta$ (Figure~\ref{fig:fdr_tpr_cs}b). Second, even when (A5) holds, the bound need not be tight. As suggested by Corollary~\ref{cor:confident_classifier}, easier clustering yields more confident clean predictions among the selected cells and thus a smaller bound on the FDR, whereas harder clustering may yield a larger one, and both effects grow with the noise level. This is consistent with the FDR remaining close to zero for $K=2$ across all values of $\delta$, and with its sharp increase with $\delta$ for $K=10$ and $K=20$ (Figure~\ref{fig:fdr_tpr_cs}c).

For $\varepsilon_-=0.06$, (A5) fails (Remark~\ref{rem:a5fail}), so again only the finite-sample bound~\eqref{eq:finite} applies (Figures~\ref{fig:fdr_tpr_cs}b and~\ref{fig:fdr_tpr_cs}c, right). When the noise level and its heterogeneity are low to moderate, TPR and FDR are close to zero, consistent with mostly empty selections. As $\delta$ increases, however, the FDR rises sharply, especially for larger $K$, and can substantially exceed $\alpha$ for $\delta>0.4$. Together with a TPR near zero, this suggests that the few non-empty selections are mostly false.

Overall, the simulations distinguish the regimes covered by Proposition~\ref{prop:finite}, both finite-sample and asymptotic. When (A5) holds, they support the predicted FDR behavior, although the bound can be loose depending on clustering difficulty. When (A5) fails, selections are more often empty; under high and heterogeneous noise, the few non-empty selections can be mostly false, leading to FDR inflation.

\section{Application} \label{realdata}

\subsection{Data and analysis pipeline}
In this Section, we apply the methods introduced in Section \ref{noisylabels} to the DE neighborhood labels obtained with LEMUR. We analyze the glioblastoma dataset of Section~\ref{motiv}, retaining the 5,000 most highly variable genes instead of 10,000 to reduce computational cost. We focus on three genes, \textit{HIST3H2A}, \textit{MBP}, and \textit{SPATA13}, which \citet{lemur} identified as potentially affected by the treatment.

We split the cells into four disjoint groups: a labeling-rule training set (28\%), a proper training set (12\%), a calibration set (10\%), and a test set (50\%). We run LEMUR on the labeling-rule training set. For each gene, the covariates of a cell are its 60-dimensional LEMUR embedding and its predicted differential expression. LEMUR cannot label a new cell independently: it builds each DE neighborhood from all cells jointly, so the label of one cell depends on the other cells. This breaks the independence that conformal methods require on calibration and test cells ((P2) in Section \ref{noisylabels}). We therefore replace LEMUR with a labeling rule that labels each cell separately: for each gene, we fit a ridge logistic regression on the labeling-rule training set to predict LEMUR neighborhood membership. We sample the noisy labels $\tilde L$ from its predicted probabilities, so that $\tilde L$ is random given the covariates, which (A1) requires. The noisy-label classifier is a second ridge logistic regression, fitted on the proper training set with the same covariates and labels sampled from the labeling rule.

\subsection{Results}
\begin{figure}[ht]
\centering
\includegraphics[width=.8\linewidth]{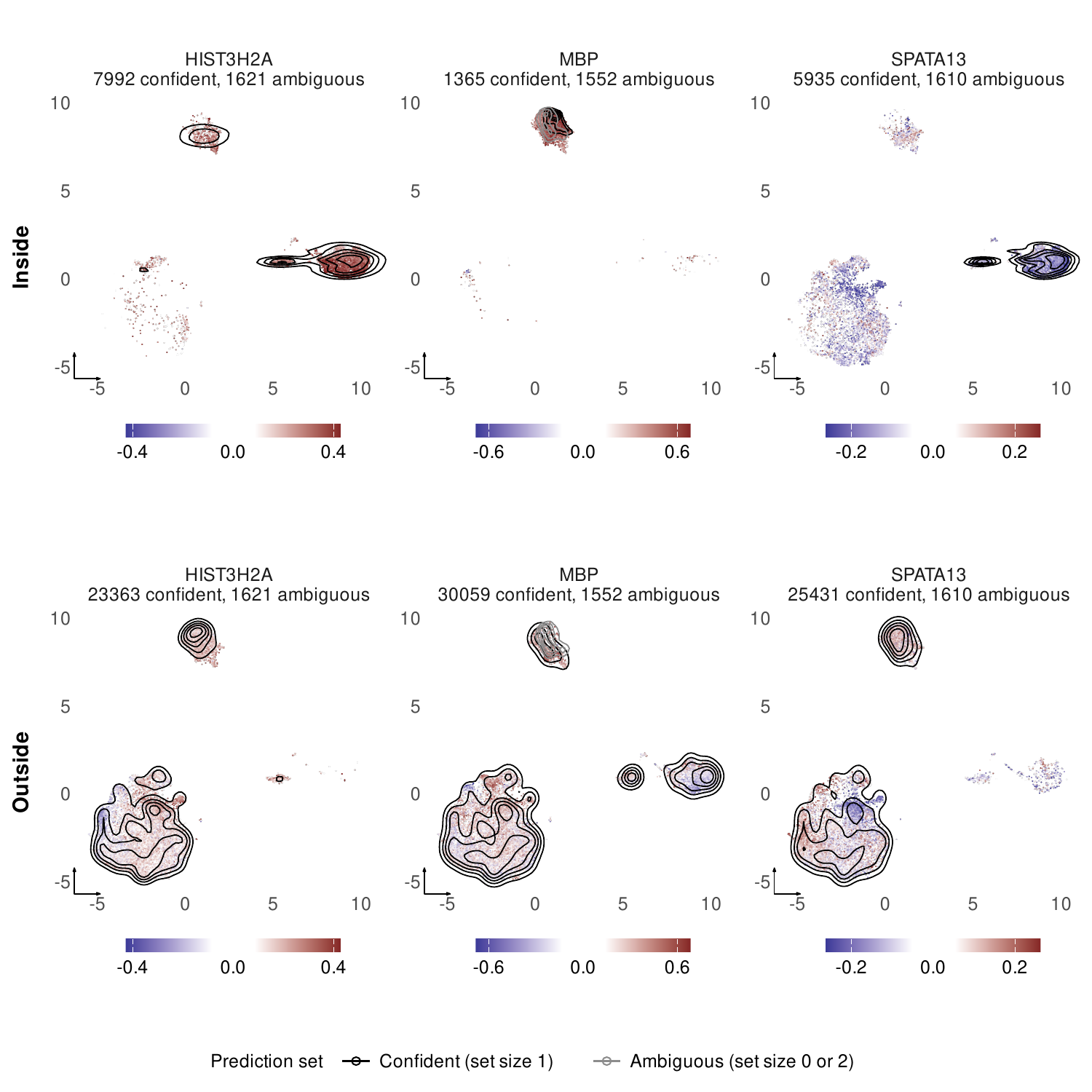}
\caption{UMAP of the test cells, grouped by LEMUR neighborhood membership (LEMUR model fitted on the labeling-rule training set) and colored by predicted DE, with density contours of the conformal prediction sets by set size.}
\label{fig:real_cc}
\end{figure}

In Figure~\ref{fig:real_cc}, test cells are separated according to their LEMUR neighborhood membership, identified on the test cells using the LEMUR model fitted on the labeling-rule training set: cells inside the neighborhood are shown in the upper panels and cells outside in the lower panels. Contours show the conformal prediction sets: black for singleton sets and grey for empty sets. Closer contour lines indicate higher cell density, and regions without contours contain too few cells of the corresponding group to reach the lowest density level.

For all three genes, $\hat q<1/2$, reflecting that the noisy-label classifier is confident on most calibration cells. Doubletons therefore cannot occur (Subsection~\ref{sec:cluster1}), and nearly all the allowed miscoverage $\alpha$ is taken up by empty sets, which about 5\% of cells receive. A cell receives an empty set when $\hat\pi_{\mathrm{noisy}}(x)$ is close to $1/2$, so empty sets identify the cells for which the noisy-label classifier is least confident. Their location on the UMAP can highlight ambiguous regions, although it does not by itself provide evidence of biological heterogeneity.

Singleton inside and outside regions are most often well separated. This is the case for tumor and myeloid cells for all three genes, as well as oligodendrocytes for \textit{SPATA13}. This suggests that those regions correspond to areas of the UMAP where the respective LEMUR assignments are less ambiguous under the labeling rule. In contrast, opposite singleton assignments locally overlap for oligodendrocytes for \textit{HIST3H2A} and \emph{MBP}. In the case of \emph{MBP}, the stronger overlap in the upper region of the UMAP coincides with a high density of empty sets, further suggesting classification ambiguity. 

Several factors may explain these overlaps. First, the coverage guarantee is marginal, so individual prediction sets may be incorrect, although this cannot be assessed here without ground-truth labels. Second, UMAP is a two-dimensional projection: cells that overlap in the UMAP may be well separated in the 61-dimensional covariate space used by the noisy-label classifier. Third, annotated cell types are themselves locally mixed (Figure~\ref{fig:celltypes}); for example, some tumor cells and oligodendrocytes occur within regions dominated by myeloid cells, and vice versa. The conformal contours can make such local differences visible and may therefore help identify potential substructure within previously annotated populations.

\begin{figure}[!htbp]
\centering
\begin{subfigure}{\linewidth}
    \centering
    \includegraphics[width=.9\linewidth]{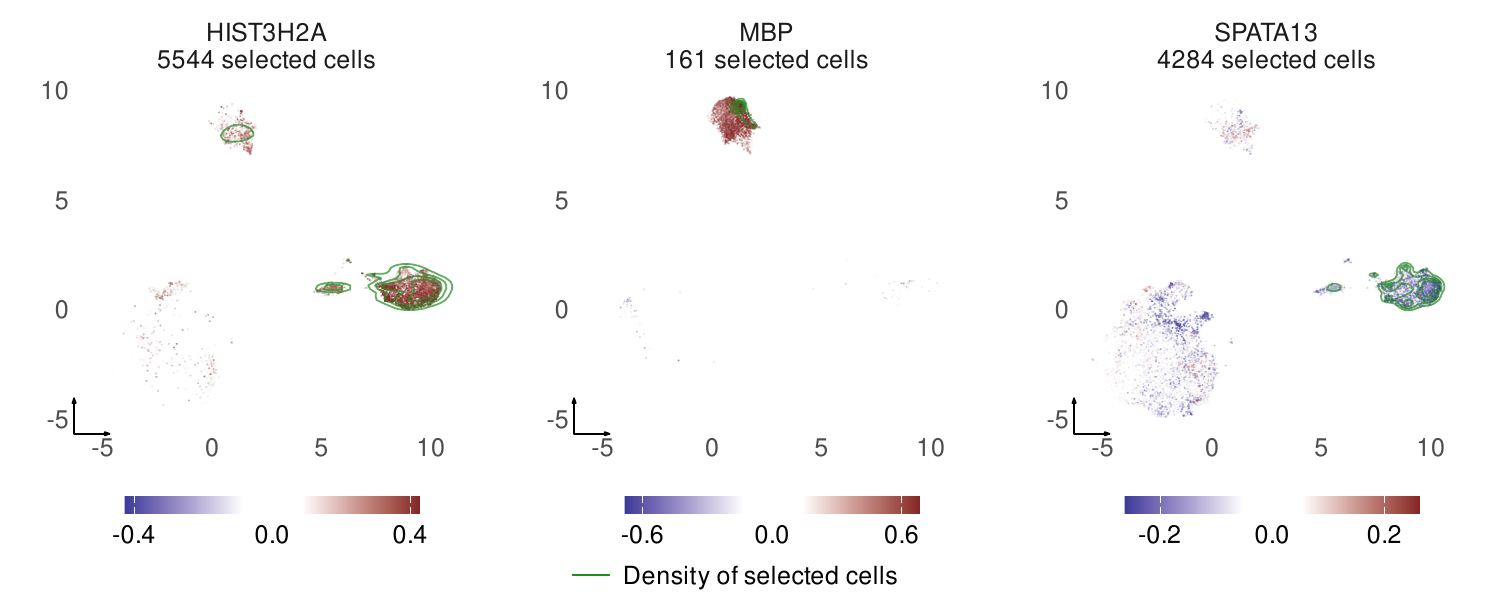}
    \subcaption{UMAP of the test cells, grouped by LEMUR neighborhood membership (LEMUR model fitted on the labeling-rule training set) and colored by predicted DE, with density contours of the conformal selection (green).}
    \label{fig:real_cs}
\end{subfigure}

\vspace{1em}

\begin{subfigure}{\linewidth}
    \centering
    \includegraphics[width=0.7\linewidth]{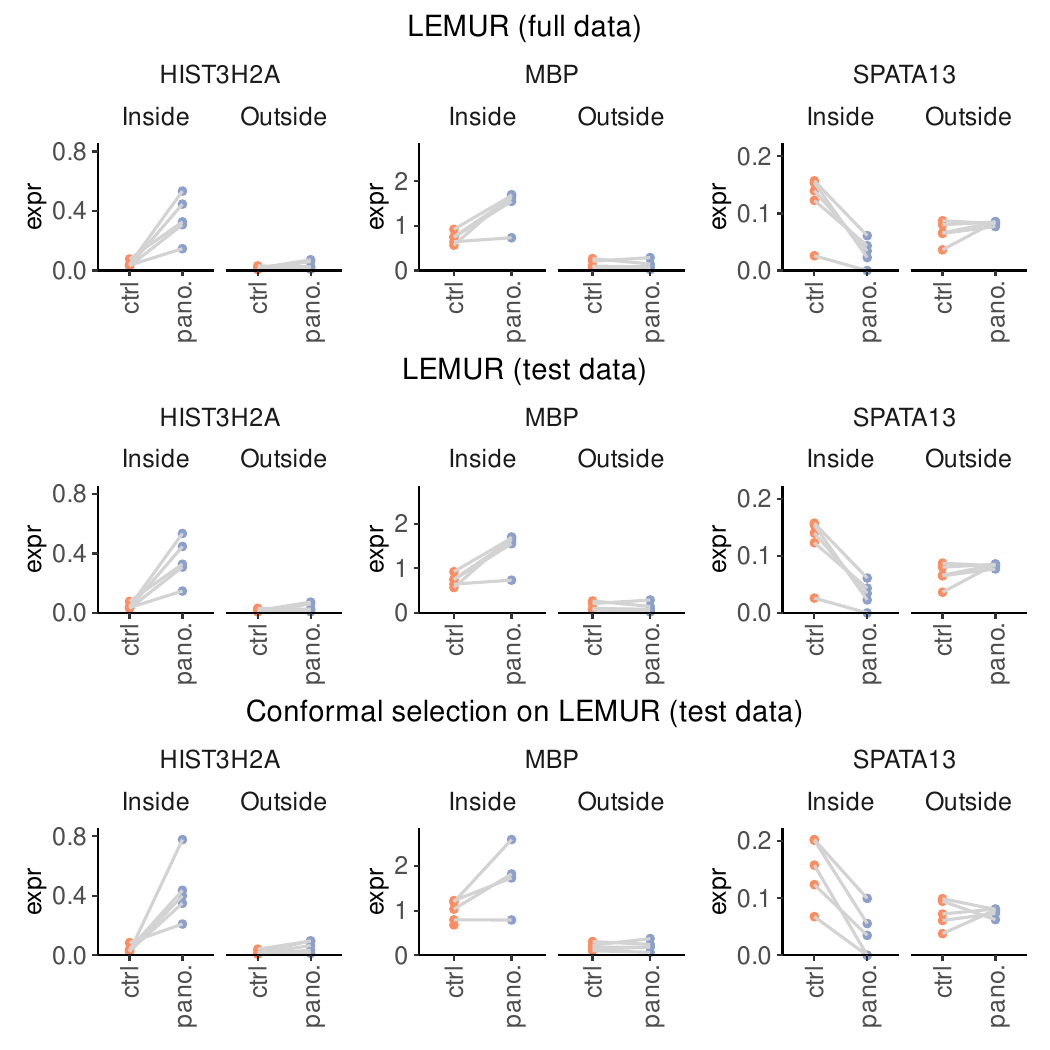}
    \subcaption{Pseudobulk gene expression by patient and condition within LEMUR neighborhoods identified on the full dataset (upper panels) and on the test cells with the LEMUR model fitted on the labeling-rule training set (middle panels), and within conformal selections on the test set (lower panels). The unpaired point in the conformal selection panel for \textit{MBP} corresponds to a patient for whom no cells were selected in the treatment condition.}
    \label{fig:real_pb}
\end{subfigure}
\caption{Results on the glioblastoma dataset: LEMUR vs.\ conformal selection.}
\label{fig:real_results}
\end{figure}

Figure~\ref{fig:real_cs} shows the same LEMUR neighborhoods together with the conformal selections, whose location is indicated by green density contours. For all three genes, the empirical check of (A5) described in Subsection~\ref{semi-synth-cs} is satisfied on the calibration data. Conformal selection generally identifies smaller and more localized subsets of cells within the LEMUR neighborhoods. For \textit{MBP}, both methods identify a region corresponding mainly to oligodendrocytes, but conformal selection retains only a small subset in the upper-right part of this region and no cells in the lower part, where myeloid cells are also present (Figure~\ref{fig:celltypes}). For \textit{HIST3H2A}, the selection is concentrated mainly in oligodendrocyte and tumor-cell regions, and for \textit{SPATA13}, in the tumor-cell region. Although DE neighborhoods need not coincide with annotated cell types, these examples illustrate how conformal selection can refine LEMUR neighborhoods into more localized subsets of cells.

We next compare the expression profiles within LEMUR neighborhoods and conformal selections (Figure~\ref{fig:real_pb}). We present three cases. The upper panels show the standard LEMUR workflow on the full dataset, as it would be used in practice. The lower panels show conformal selections, which are only available on the test set (50\% of the data). The middle panels show LEMUR neighborhoods identified on the test cells, using the LEMUR model fitted on the labeling-rule training set, so that LEMUR and conformal selection can be compared on the same cells. All three recover similar overall expression patterns. For some patients, conformal selection identifies subsets of cells with larger expression differences between conditions. Since both LEMUR and conformal selection rely on the predicted DE, this is not explained by this covariate alone; it may partly reflect that conformal selection retains a smaller and more stringent subset of cells.

The two conformal procedures are generally consistent: regions receiving inside singleton prediction sets largely overlap those retained by conformal selection. For \textit{MBP}, however, conformal selection retains a substantially smaller subset of cells than those receiving inside singleton sets. The corresponding region exhibits overlapping inside and outside singleton assignments (Figure~\ref{fig:real_cc}) and a mixture of annotated cell types (Figure~\ref{fig:celltypes}), suggesting a more complex local structure. This difference reflects the distinct objectives of the two procedures. Conformal selection focuses on differences, identifying cells that stand out from the LEMUR-defined outside population. Conformal prediction sets focus on similarity, assessing how confidently each cell can be assigned to its LEMUR-defined group. The two procedures therefore provide complementary information rather than estimating the same quantity.

\section{Discussion} \label{sec:discussion}
We introduced a conformal framework for inference on a target cell population when only data-derived labels are available. By treating these labels as noisy surrogates of the true labels, we derived statistical results on the unobserved truth under symmetric, instance-dependent label noise. We proposed two methods, each with its own objective, guarantee and assumptions: conformal prediction sets assign each cell a set of plausible labels with marginal coverage of the true labels, and conformal selection identifies cells belonging to the target cell group with finite-sample and asymptotic bounds on the FDR. Our empirical results illustrated how label noise reduces the informativeness of prediction sets and the power of conformal selection.

Our conformal prediction-set procedure is related to \citet{cc}, who consider a fully unsupervised setting. Their coverage guarantees rely on properties of the clustering procedure, including consistency and stability. We formulate the problem as supervised learning with noisy labels. Our guarantees rely on assumptions about the label noise mechanism. The two approaches offer complementary perspectives, and the choice between them depends on the available knowledge and the assumptions one is willing to make.

Our conformal selection procedure is related to the conformal clustering method of \citet{cc2015}. Their guarantee concerns the selection of points from a common reference distribution to be clustered rather than the resulting clusters. \citet{cc2015} provide a marginal guarantee for a new observation, whereas we derive an FDR bound for the simultaneous selection of multiple observations.

We applied both conformal methods to LEMUR-derived neighborhoods in Section~\ref{realdata}. Most assumptions of Section~\ref{noisylabels} cannot be verified in practice: (A1), (A3) and (A4) involve the true labels, and (A2) involves the noisy class probability $\tilde\pi$. Only (A5) depends solely on the noisy labels and the noisy-label classifier. Its empirical check (Subsection~\ref{semi-synth-cs}) is a finite-sample estimate that may pass even when (A5) fails in the population, but it provides a practical diagnostic that requires no true labels. Applications of our framework without clean labels, including the LEMUR application, should therefore be interpreted as exploratory.

For conformal prediction sets, (A2) requires $\hat\pi_{\mathrm{noisy}}(x)$ and $\tilde\pi(x)$ to lie on the same side of $\tfrac12$ for every $x$; under (A1) and (A3), this decision then also agrees with that of the clean class probability $\pi$. Since $\tilde\pi$ is unknown, (A2) can be neither checked nor reliably estimated, as estimating $\tilde\pi$ is precisely the task of the noisy-label classifier. However, (A2) constrains only the side of $\tfrac12$ on which $\hat\pi_{\mathrm{noisy}}$ falls, not its calibration. A consistent noisy-label classifier satisfies it asymptotically away from the decision boundary, so that finite-sample errors mainly affect cells with $\tilde\pi(x)$ close to $\tfrac12$, which tend to receive a doubleton and are then covered regardless; model misspecification may, however, affect larger regions. In our simulations, where neither (A2) nor (A5) was enforced, coverage remained above $1-\alpha$ whenever (A3) held. Since our proof relies on (A2) pointwise, quantifying the impact of its violation on coverage, and more generally of departures from (A1)--(A5) on the coverage and FDR results, for instance through simulations that isolate each violation, remains an important direction for future work.

A further limitation of our framework is that it requires splitting the data into four subsets rather than the usual three. This may be problematic when sample sizes are small. In single-cell applications, this limitation depends on the level at which replicates are defined. In pseudobulk approaches, replicates are typically defined at the biological sample level, i.e. patient level. The number of available replicates is therefore often limited, making it difficult or even impossible to split the data into four subsets. In the present work, cells are treated as exchangeable units, as in cell-level analyses such as clustering, whereas differential expression tests typically account for patient-level dependence through pseudobulk aggregation. Since large numbers of cells are available, splitting them into four subsets is not a concern; accounting for dependence between cells from the same patient is left for future work.

The present work is restricted to binary group membership and symmetric label noise. Extending existing multiclass conformal prediction results \citep{cp_noisy_labels,sesia2025adaptive,bortolotti2026} to instance-dependent label noise is left for future work. Symmetric noise may also be restrictive in clustering, as cells from a small population may be more likely to be wrongly assigned to a larger population than vice versa. A natural extension would allow the flip probabilities $\varepsilon_\ell(x)$, $\ell\in \{0,1\}$, to depend on both the covariates and the true class. Class-dependent noise without covariate dependence has been considered by \citet{sesia2025adaptive} and \citet{bortolotti2026}, but combining both forms of dependence without clean labels remains, to our knowledge, open.

Finally, the conformal procedures could be corrected for label noise rather than only accounting for its effect on the guarantees. Existing methods can adjust conformal prediction when the noise model is known \citep{sesia2025adaptive,bortolotti2026} and correct conformal selection under label noise \citep{noisy_cs}. In our setting, however, we have no access to the clean labels or information about the noise model. Developing corrections in this setting therefore remains an open problem.

\section*{Acknowledgments}
AI tools (Claude Opus 5.5 at medium effort) were used to improve the wording of the manuscript, to assist with and check mathematical proofs, and to write code for the simulations. Outputs were systematically reviewed and checked by the authors.

\section*{Data and code availability}
R code to reproduce the example in Section \ref{motiv}, the semi-synthetic simulations in Section \ref{res}, and the application on real data in Section \ref{realdata} is available at \url{https://github.com/juslecl/conformeR-paper}. Raw sequencing data and processed count matrices of the glioblastoma dataset are available on the Gene Expression Omnibus (GEO) under accession GSE148842 (\url{https://www.ncbi.nlm.nih.gov/geo/query/acc.cgi?acc=GSE148842}). The application of the conformal layers to LEMUR is implemented in the R package \texttt{conformeR}, available on Bioconductor (\url{https://bioconductor.org/packages/conformeR}).
\bibliography{bibphd}
\newpage
\appendix
\section{Proofs} \label{app:proofs}

\subsection{Proof of Proposition \ref{prop:coverage}}
\begin{proof}
We rely on the existing result of \citet{cp_noisy_labels}, applied to the binary case.

\begin{fact}[{\citet[Proposition~2 and Corollary~1]{cp_noisy_labels}}] \label{fact_einbinder}
Assume that the noise satisfies the following two conditions, for all $x$:
\begin{enumerate}
    \item $\left|\tilde\pi(x) - \tfrac12\right| \le \left|\pi(x) - \tfrac12\right|$;
    \item $\pi(x) \le 1-\pi(x) \iff  \tilde\pi(x) \le 1-\tilde \pi(x)$.
\end{enumerate}
Let $\hat{\mathcal{C}}_{\mathrm{noisy}}$ be constructed from the noisy labels as described in Subsection~\ref{sec:cluster1}, using the HPS score. Assume that the calibration and test observations are i.i.d. and that the noisy-label classifier ranks the classes in the same order as the noisy class probability $\tilde\pi$. Then
\begin{equation}
    1-\alpha \le \mathbb P\left(L_{\mathrm{test}} \in \hat{\mathcal{C}}_{\mathrm{noisy}}(X_{\mathrm{test}})\right)
\le 1-\alpha + \frac{1}{n'+1} + \frac12 \sum_{\ell\in\{0,1\}} \left|\mathbb P(\tilde L=\ell)-\mathbb P( L=\ell) \right|.
 \label{eq:fact_einbinder} \end{equation}

\end{fact}
We show that the conditions for Fact \ref{fact_einbinder} hold in our case.
Conditioning on $L_{\mathrm{test}}$ and under (A1),
\begin{align}
    \tilde\pi(x)
    &= \sum_{\ell \in \{0,1\}}\mathbb P(\tilde L_\mathrm{test}=1\mid L_\mathrm{test}=\ell, X_{\mathrm{test}}=x)\,\mathbb P( L_\mathrm{test}=\ell\mid X_{\mathrm{test}}=x) \nonumber\\
    &= (1-\varepsilon(x))\,\pi(x)+\varepsilon(x)\,\big(1-\pi(x)\big) \nonumber\\
    &= \varepsilon(x) +(1-2\varepsilon(x))\,\pi(x).  \label{eq:tildepi}
\end{align}
Subtracting $\tfrac12$ from both sides gives
\begin{equation}
    \tilde\pi(x) - \tfrac12 = (1-2\varepsilon(x))\left(\pi(x) - \tfrac12\right)
\label{eq:key}
\end{equation}

By (A3), $0 < 1-2\varepsilon(x) < 1$. Taking absolute values in Equation \eqref{eq:key} yields,
\begin{equation}
    \left|\tilde\pi(x) - \tfrac12\right| = (1-2\varepsilon(x))\left|\pi(x) - \tfrac12\right| \le \left|\pi(x) - \tfrac12\right|,
\label{eq:flat}
\end{equation}
which is condition~1 of Fact~\ref{fact_einbinder}. For condition~2, since subtracting $\tfrac12$ and multiplying by $1-2\varepsilon(x) > 0$ both preserve inequalities, Equation \eqref{eq:key} gives
\begin{equation}
\pi(x)\le 1-\pi(x) \iff \pi(x)-\tfrac12\le 0
\iff (1-2\varepsilon(x))\bigl(\pi(x)-\tfrac12\bigr)\le 0
\iff \tilde\pi(x)\le 1-\tilde\pi(x).
\label{eq:equi}
\end{equation}
By Equations \eqref{eq:flat} and \eqref{eq:equi}, the noise model (A1) satisfies the conditions of Fact~\ref{fact_einbinder}. The prediction set relies on the HPS score built with the noisy-label classifier $\hat \pi_{\mathrm{noisy}}$, which, by (A2), ranks the classes in the same order as the noisy class probability $\tilde\pi$. Moreover, $\hat \pi_{\mathrm{noisy}}$ is trained independently of the calibration and test data by (P1), and the covariates and true labels of the calibration and test data are i.i.d.\ by (P2), as required by Fact \ref{fact_einbinder}. Hence, Equation \eqref{eq:fact_einbinder} applies.

We now simplify the upper bound of Equation \eqref{eq:fact_einbinder}.

\begin{align*}
\frac12 \sum_{\ell\in\{0,1\}}
\left|
\mathbb P(\tilde L=\ell)-\mathbb P(L=\ell)
\right|
&=
\left|\mathbb P(\tilde L=1)-\mathbb P(L=1)\right|\\
&=
\left|
\mathbb E\big[\mathbb P(\tilde L=1\mid X)\big]
-
\mathbb E\big[\mathbb P(L=1\mid X)\big]
\right|\\
&=
\left|
\mathbb E\big[\tilde\pi(X)-\pi(X)\big]
\right|\\
&=
\left|
\mathbb E\Big[
(1-\varepsilon(X))\pi(X)
+\varepsilon(X)(1-\pi(X))
-\pi(X)
\Big]
\right|,
\qquad \text{by \eqref{eq:tildepi}}\\
&\le
\mathbb E\left[
\left|
\varepsilon(X)(1-2\pi(X))
\right|
\right]\\
&=
\mathbb E\left[
\varepsilon(X)\left|1-2\pi(X)\right|
\right]\\
&\le
\mathbb E[\varepsilon(X)].
\end{align*}
Plugging this bound into the upper bound of Equation \eqref{eq:fact_einbinder} yields the claim.
\end{proof}
\subsection{Proof of Remark \ref{rem:a5fail}}
\begin{proof}
Conditioning on $\mathcal{D}_1 \cup \mathcal{D}_2$, $A = \{\hat\pi_{\mathrm{noisy}}(X_{n'+j}) \ge t_0\}$ is an event determined by $X$, with $\mathbb{P}(A) > 0$. Assume $\varepsilon_- \ge \alpha$. By (A4), $\varepsilon_+<1-\varepsilon_-\le1-\alpha$. Under (A1),
\begin{align*}
\mathbb{P}(\tilde L = 0 \mid A)
&= \mathbb{E}\bigl[\mathbb{P}(\tilde L = 0 \mid X_{n'+j}) \mid A\bigr] \\
&= \mathbb{E}\bigl[\bigl(1-\varepsilon(X_{n'+j})\bigr)\bigl(1-\pi(X_{n'+j})\bigr) + \varepsilon(X_{n'+j})\,\pi(X_{n'+j}) \mid A\bigr] \\
&\ge \mathbb{E}\bigl[\min\{\varepsilon(X_{n'+j}), 1-\varepsilon(X_{n'+j})\} \mid A\bigr] \\
&\ge \min\{\varepsilon_-, 1-\varepsilon_+\} \ge \alpha,
\end{align*}
which contradicts (A5).
Moreover, \[\mathbb P(\tilde L=0\mid A)=\mathbb P(L=0\mid A)+\mathbb E[\varepsilon(X)(2\pi(X)-1)\mid A]\le \mathbb P(L=0\mid A)+\mathbb E[\varepsilon(X)\mid A],\] which gives the sufficient condition.
\end{proof}

\subsection{Proof of Proposition \ref{prop:finite}}
\begin{proof}
We first state and prove a Lemma.
\begin{lemma}\label{lem:identity}
Under the assumptions of Proposition \ref{prop:finite},
\begin{equation}\label{eq:sandwich}
(1-2\bar\varepsilon)\,\FDR_\mathrm{clean}+\varepsilon_-\,\mathbb P(\mathcal{R}_\mathrm{noisy}\ne\emptyset)
\;\le\; \FDR_{\mathrm{noisy}}
\end{equation}
where $\FDR_{\mathrm{noisy}}$ is the FDR of the procedure on the noisy labels.
\end{lemma}
\begin{proof}
For each test cell $j\in\{1,\dots,m\}$, let $I_j=\mathbf 1\{j\in\mathcal{R}_\mathrm{noisy}\}/\max(1,|\mathcal{R}_\mathrm{noisy}|)$, so that
\[
\FDR_{\mathrm{noisy}}=\sum_{j=1}^m\mathbb E\bigl[I_j\,\mathbf 1\{\tilde L_{n'+j}=0\}\bigr],\qquad
\FDR_\mathrm{clean}=\sum_{j=1}^m\mathbb E\bigl[I_j\,\mathbf 1\{L_{n'+j}=0\}\bigr].
\]
Let $G$ be the random vector made of the calibration data, the features and true labels of the test cells, and $U_1,\dots,U_m$; by (P1), $\hat \pi_{\mathrm{noisy}}$ is fixed. The vector $G$ contains everything the selection rule uses, so each $I_j$ is a function of $G$. By (P2), the triplet $(X_{n'+j},L_{n'+j},\tilde L_{n'+j})$ is independent of the other cells, and the $U_j$ are independent of the cells; hence, given $(X_{n'+j},L_{n'+j})$, the label $\tilde L_{n'+j}$ is independent of the remaining components of $G$. Using (A1),
\[
\mathbb P(\tilde L_{n'+j}=0\mid G)
=\mathbb P(\tilde L_{n'+j}=0\mid X_{n'+j},L_{n'+j})
=(1-\varepsilon(X_{n'+j}))\,\mathbf 1\{L_{n'+j}=0\}+\varepsilon(X_{n'+j})\,\mathbf 1\{L_{n'+j}=1\},
\]
which equals $(1-2\varepsilon(X_{n'+j}))\,\mathbf 1\{L_{n'+j}=0\}+\varepsilon(X_{n'+j})$. By the law of total expectation, and since $I_j$ is a function of $G$,
\begin{align*}
\mathbb E\bigl[I_j\,\mathbf 1\{\tilde L_{n'+j}=0\}\bigr]
&=\mathbb E \Bigl[\mathbb E\bigl[I_j\,\mathbf 1\{\tilde L_{n'+j}=0\}\mid G\bigr]\Bigr]
= \mathbb E\bigl[I_j\,\mathbb P(\tilde L_{n'+j}=0\mid G)\bigr]\\
&=\mathbb E\Bigl[I_j\bigl\{(1-\varepsilon(X_{n'+j}))\,\mathbf 1\{L_{n'+j}=0\}+\varepsilon(X_{n'+j})\,\mathbf 1\{L_{n'+j}=1\}\bigr\}\Bigr].
\end{align*}
Summing over $j\in\{1,\dots,m\}$ gives,
\begin{equation}\label{eq:identity}
\FDR_{\mathrm{noisy}}
=\mathbb E\Biggl[\frac{\sum_{j\in\mathcal{R}_\mathrm{noisy}}\bigl\{(1-2\varepsilon(X_{n'+j}))\mathbf 1\{L_{n'+j}=0\}+\varepsilon(X_{n'+j})\bigr\}}{\max(1,|\mathcal{R}_\mathrm{noisy}|)}\Biggr].
\end{equation}
For \eqref{eq:sandwich}, note that $\sum_{j=1}^m I_j = |\mathcal{R}_\mathrm{noisy}|/\max(1,|\mathcal{R}_\mathrm{noisy}|) = \mathbf 1\{\mathcal{R}_\mathrm{noisy}\neq\emptyset\}$, so that
\[
\sum_{j=1}^m\mathbb E\bigl[I_j\,\mathbf 1\{L_{n'+j}=1\}\bigr]
=\mathbb P(\mathcal{R}_\mathrm{noisy}\neq\emptyset)-\sum_{j=1}^m\mathbb E\bigl[I_j\,\mathbf 1\{L_{n'+j}=0\}\bigr]
= \mathbb P (\mathcal{R}_\mathrm{noisy} \ne \emptyset)-\FDR_\mathrm{clean} .
\]
Since $\varepsilon_-\le\varepsilon(X_{n'+j})\le\varepsilon_+$ by (A4), we obtain
\begin{align*}
    \sum_{j=1}^m\mathbb E\bigl[I_j\,\mathbf 1\{\tilde L_{n'+j}=0\}\bigr]=\FDR_{\mathrm{noisy}}
&\ge (1-\varepsilon_+)\,\FDR_\mathrm{clean}+\varepsilon_-\,(\mathbb P (\mathcal{R}_\mathrm{noisy} \ne \emptyset)-\FDR_\mathrm{clean})\\
&=(1-2\bar\varepsilon)\,\FDR_\mathrm{clean}+\varepsilon_-\,\mathbb P (\mathcal{R}_\mathrm{noisy} \ne \emptyset).
\end{align*}
\end{proof}
By (P2), the calibration and test observations $\{(X_i,\tilde L_i)\}_{i=1}^{n'+m}$ are i.i.d. By (P1), $\hat\pi_{\mathrm{noisy}}$ and hence the clipped score $\tilde s_{\mathrm{clipped}}(x,\tilde\ell)$ are fixed, with $\tilde s_{\mathrm{clipped}}(x,\tilde\ell)$ nondecreasing in $\tilde\ell$. Moreover, $U_1,\ldots,U_m\stackrel{\mathrm{i.i.d.}}{\sim}\mathrm{Unif}(0,1)$ are independent of the observations, and the test scores are $\{\tilde s_{\mathrm{clipped}}(X_{n'+j},0)\}_{j=1}^{m}$. Therefore, applying the Benjamini--Hochberg (BH) procedure at level $\alpha$ to the $p$-values in \eqref{eq:noisy_p} yields a selection set $\mathcal R_\mathrm{noisy} \subseteq\{1,\ldots,m\}$ satisfying \citep[Theorem~2.3]{JMLR:v24:22-1176}
\begin{equation}
    \FDR_{\mathrm{noisy}}\le \alpha.
    \label{fact:jc}
\end{equation}
Combining Equation \eqref{fact:jc} with Lemma \ref{lem:identity} gives,
\[(1-2\bar\varepsilon)\,\FDR_\mathrm{clean}+\varepsilon_-\,\mathbb P(\mathcal{R}_\mathrm{noisy}\ne\emptyset)
\;\le\; \FDR_{\mathrm{noisy}}\le \alpha\ \Rightarrow \FDR_\mathrm{clean}\;\le\;\frac{\alpha-\varepsilon_-\mathbb P(\mathcal{R}_\mathrm{noisy}\ne\emptyset)}{1-2\bar\varepsilon},\]
since $\varepsilon_-+\varepsilon_+<1$ by (A4).

\medskip
Now assume that (A5) holds.
Let $r=\mathbb P(\hat{\pi}_\mathrm{noisy}(X)\ge t_0)$ and $\tilde v=\mathbb P(\tilde L=0,\ \hat{\pi}_\mathrm{noisy}(X)\ge t_0)$, and set $c=\alpha r-\tilde v$. By (A5), $r > 0$ and $\tilde v<\alpha r$, hence $c>0$. Consider
\[
N=\sum_{j=1}^m \mathbf 1\{\hat{\pi}_\mathrm{noisy}(X_{n'+j})\ge t_0\},\qquad
\hat F=\frac{1+\sum_{i=1}^{n'} \mathbf 1\{\tilde L_i=0,\ \hat{\pi}_\mathrm{noisy}(X_i)\ge t_0\}}{n'+1}.
\]
Calibration cells with $\tilde L_i=1$ have score $+\infty$ and never contribute to the sums in \eqref{eq:noisy_p}. Since $U_j\le1$ and $\tilde s_\mathrm{clipped}(X_i,0)=-\hat{\pi}_\mathrm{noisy}(X_i)$,
\[
\tilde p_j\le\frac{1+\sum_{i=1}^{n'} \mathbf 1\{\tilde L_i=0,\ \hat{\pi}_\mathrm{noisy}(X_i)\ge \hat{\pi}_\mathrm{noisy}(X_{n'+j})\}}{n'+1}.
\]
If $\hat{\pi}_\mathrm{noisy}(X_{n'+j})\ge t_0$, every calibration cell with $\hat{\pi}_\mathrm{noisy}(X_i)\ge \hat{\pi}_\mathrm{noisy}(X_{n'+j})$ also has $\hat{\pi}_\mathrm{noisy}(X_i)\ge t_0$, hence $\tilde p_j\le\hat F$. Now suppose that $N\ge1$ and $\hat F\le\alpha N/m$. Then the $N$ test cells with $\hat{\pi}_\mathrm{noisy}(X_{n'+j})\ge t_0$ all have $\tilde p_j\le\hat F\le\alpha N/m$, so the $N$-th smallest p-value is at most $\alpha N/m$, and BH selects at least $N\ge1$ cells. Hence
\[
\{\mathcal{R}_\mathrm{noisy}=\emptyset\}\subseteq\{N=0\}\cup\{\hat F>\alpha N/m\}.
\]
Since
\[
\hat F-\alpha N/m=(\hat F-\tilde v)+\alpha(r-N/m)-c,
\]
the event $\{\hat F>\alpha N/m\}$ requires $\hat F-\tilde v> c/2$ or $N/m< r-c/(2\alpha)$. Moreover, $c\le\alpha r$ gives $r-c/(2\alpha)\ge r/2>0$, so the event $\{N=0\}$ is contained in the second one. Hence
\[
\mathbb P(\mathcal{R}_\mathrm{noisy}=\emptyset)
\le\mathbb P\Bigl(\frac Nm< r-\frac c{2\alpha}\Bigr)
+\mathbb P\Bigl(\hat F-\tilde v>\frac c2\Bigr).
\]
By (P2), the triplets $(X_i,L_i,\tilde L_i)$ are i.i.d., and $\hat \pi_{\mathrm{noisy}}$ is fixed. Therefore $N$ is a sum of $m$ i.i.d.\ Bernoulli$(r)$ variables, and Hoeffding's inequality gives
\[
\mathbb P\Bigl(\frac Nm< r-\frac c{2\alpha}\Bigr)\le\exp\Bigl(-\frac{m\,c^2}{2\alpha^2}\Bigr).
\]
Similarly, $Z_i=\mathbf 1\{\tilde L_i=0,\ \hat{\pi}_\mathrm{noisy}(X_i)\ge t_0\}$, $i=1,\dots,n'$, are i.i.d.\ Bernoulli$(\tilde v)$, and
\[
\hat F-\tilde v=\frac{\sum_{i=1}^{n'}(Z_i-\tilde v)+1-\tilde v}{n'+1}.
\]
If $\hat F-\tilde v>c/2>0$, the numerator is positive, so $\sum_{i=1}^{n'}(Z_i-\tilde v)+1 > (n'+1)\,c/2 \ge n'c/2$. Hence, for $n'>2/c$,
\[
\mathbb P\Bigl(\hat F-\tilde v>\frac c2\Bigr)
\le\mathbb P\Bigl(\frac1{n'}\sum_{i=1}^{n'}(Z_i-\tilde v)>\frac c2-\frac1{n'}\Bigr)
\le\exp\Bigl(-2n'\Bigl(\frac c2-\frac1{n'}\Bigr)^2\Bigr).
\]
Writing $\eta_{n',m}:=\exp\bigl(-2n'(c/2-1/n')^2\bigr)+\exp\bigl(-m\,c^2/(2\alpha^2)\bigr)$ for $n'>2/c$, we obtain $\mathbb P(\mathcal{R}_\mathrm{noisy}=\emptyset)\le\eta_{n',m}$, and plugging this into \eqref{eq:finite} gives
\[
\FDR_\mathrm{clean}\le\frac{\alpha-\varepsilon_-(1-\eta_{n',m})}{1-2\bar\varepsilon}.
\]
Since $\eta_{n',m}\to0$ as $n',m\to\infty$, this yields \eqref{eq:asymp}.
\end{proof}

\subsection{Proof of Corollary \ref{cor:confident_classifier}}
\begin{proof}
Define $I_j$ as in the proof of Proposition \ref{prop:finite}, and let $G'$ collect the calibration data, the test features and the tie-breaking variables. The selection set $\mathcal{R}_\mathrm{noisy}$ is computed from $G'$ and the fixed noisy-label classifier $\hat \pi_{\mathrm{noisy}}$. Hence $I_j$ is a function of $G'$, and so is $\varepsilon(X_{n'+j})$. Moreover, by (P2), given $X_{n'+j}$, the label $L_{n'+j}$ is independent of the other components of $G'$, so that $\mathbb E\bigl[\mathbf 1\{L_{n'+j}=1\}-\mathbf 1\{L_{n'+j}=0\}\mid G'\bigr]=2\pi(X_{n'+j})-1$. From Equation~\eqref{eq:identity}, 
    \begin{align*}
        \FDR_{\mathrm{noisy}}
&=\sum_{j=1}^m\mathbb E\bigl[I_j\bigl\{(1-2\varepsilon(X_{n'+j}))\mathbf 1\{L_{n'+j}=0\}+\varepsilon(X_{n'+j})\bigr\}\bigr]\\
&=\FDR_\mathrm{clean}+\sum_{j=1}^m\mathbb E\bigl[I_j\,\varepsilon(X_{n'+j})
(\mathbf 1\{L_{n'+j}=1\}-\mathbf 1\{L_{n'+j}=0\})\bigr]\\
&=  \FDR_\mathrm{clean}+\sum_{j=1}^m\mathbb E\Bigl[I_j\,\varepsilon(X_{n'+j})\,
\mathbb E\bigl[\mathbf 1\{L_{n'+j}=1\}-\mathbf 1\{L_{n'+j}=0\}\bigm|G'\bigr]\Bigr]\\
&= \FDR_\mathrm{clean}+\sum_{j=1}^m\mathbb E\Bigl[I_j\,\varepsilon(X_{n'+j})\bigl(2\pi(X_{n'+j})-1\bigr)\Bigr]
    \end{align*}
 Then by Equation \eqref{fact:jc},
    \[
        \FDR_{\mathrm{noisy}} \leq \alpha
        \Rightarrow \FDR_\mathrm{clean} \leq \alpha-\sum_{j=1}^m\mathbb E\Bigl[I_j\,\varepsilon(X_{n'+j})\bigl(2\pi(X_{n'+j})-1\bigr)\Bigr]
    \]
\end{proof}

\section{Additional figures} \label{app:figs}
\subsection{Illustration of Assumption (A5)} 
\begin{figure}[ht]
  \centering
  \resizebox{\textwidth}{!}{
\begin{tikzpicture}[
  declare function={
    fz(\x)  = 30*\x*(1-\x)^4;      
    fo(\x)  = 30*\x^4*(1-\x);        
    Sz(\x)  = (1-\x)^5*(1+5*\x);    
    So(\x)  = 1-\x^5*(6-5*\x); 
    pz(\x)  = 0.7*Sz(\x)/(0.7*Sz(\x)+0.3*So(\x)); 
    h(\x,\e)= \e+(1-2*\e)*pz(\x);  
    dz(\t)  = (1-\epsA)*0.7*fz(-\t)+\epsA*0.3*fo(-\t); 
    do(\t)  = \epsA*0.7*fz(-\t)+(1-\epsA)*0.3*fo(-\t);
  }]
\def\epsA{0.08} 
\def\epsB{0.25} 
\def\al{0.2}   
\def\tstar{-0.567}
\def\tzero{-0.70} 
\begin{groupplot}[
  group style={group size=2 by 1, horizontal sep=2.2cm},
  width=8.5cm, xmin=-1, xmax=0, axis lines=left, tick label style={font=\small},
  label style={font=\small}]
 
\nextgroupplot[height=6.5cm, ymin=0, ymax=2.25, ytick=\empty,
  xlabel={score $-\hat{\pi}_\mathrm{noisy}(x)$},
  ylabel={density},
  title={\small (a) Region $-\hat{\pi}_\mathrm{noisy}(x)\le -t_0$ s.t. $\text{Proportion of noisy nulls}=\mathbb P(\tilde L=0\mid \hat{\pi}_\mathrm{noisy}(x)\ge t_0)<\alpha$}]
  \fill[gray!12] (axis cs:-1,0) rectangle (axis cs:\tzero,2.25);
  \draw[thick, red!75!black] (axis cs:-0.62,2.12) -- (axis cs:-0.57,2.12)
    node[right, black, font=\footnotesize] {$\tilde L=0$ (outside)};
  \draw[thick, blue!70!black] (axis cs:-0.62,1.95) -- (axis cs:-0.57,1.95)
    node[right, black, font=\footnotesize] {$\tilde L=1$ (inside)};
  \addplot[forget plot, draw=none, fill=blue!20, domain=-1:\tzero, samples=60] {do(x)} \closedcycle;
  \addplot[forget plot, draw=none, fill=red!45, domain=-1:\tzero, samples=60] {dz(x)} \closedcycle;
  \addplot[forget plot, domain=-1:0, samples=120, thick, red!75!black] {dz(x)};
  \addplot[forget plot, domain=-1:0, samples=120, thick, blue!70!black] {do(x)};
  \draw[dashed] (axis cs:\tzero,0) -- (axis cs:\tzero,2.25);
  \node[font=\footnotesize] at (axis cs:-0.85,2.05) {$-\hat{\pi}_\mathrm{noisy}(x)\le -t_0$};
  \draw[->, red!60!black, thin] (axis cs:-0.65,.95) -- (axis cs:-0.80,0.06);
  \node[font=\footnotesize, red!60!black, anchor=south west, align=left] at (axis cs:-0.7,1)
    {$\tilde L=0$ below $-t_0$:\\ true nulls\\ + corrupted\\ labels};
 
\nextgroupplot[height=6.5cm, ymin=0, ymax=0.72,
  ytick={0,\epsA,\al,\epsB}, yticklabels={$0$,$\varepsilon_{\mathrm{low}}$,$\alpha$,$\varepsilon_{\mathrm{high}}$},
  ylabel={Proportion of noisy nulls}, xlabel={cutoff $-t$},
  title={\small (b) Admissible cutoffs $t_0$},
  xtick={-1,-0.8,-0.4,-0.2,0}, extra x ticks={\tzero,\tstar},
  extra x tick labels={$-t_0$,$-t^\star$},
  extra x tick style={tick label style={font=\small, yshift=-1pt}}]
  \fill[green!12] (axis cs:-1,0) rectangle (axis cs:\tstar,\al);
  \node[font=\footnotesize, green!35!black, align=center] at (axis cs:-0.76,0.045)
    {admissible $-t_0$};
  \draw[thick, black] (axis cs:-1,\al) -- (axis cs:0,\al)
    node[pos=0.99, font=\footnotesize, anchor=north east] {target level $\alpha$};
  \draw[densely dotted, red!75!black] (axis cs:-1,\epsA) -- (axis cs:0,\epsA);
  \draw[densely dotted, orange!80!black] (axis cs:-1,\epsB) -- (axis cs:0,\epsB);
  \addplot[domain=-0.995:0, samples=150, very thick, red!75!black] {h(-x,\epsA)};
  \addplot[domain=-0.995:0, samples=150, very thick, dashed, orange!80!black] {h(-x,\epsB)};
  \draw[->, red!75!black] (axis cs:-0.24,0.33) -- (axis cs:-0.39,0.38);
  \node[font=\footnotesize, red!75!black, anchor=west, align=left] at (axis cs:-0.25,0.33)
    {low noise:\\ (A5) holds};
  \draw[->, orange!80!black] (axis cs:-0.66,0.52) -- (axis cs:-0.56,0.335);
  \node[font=\footnotesize, orange!80!black, anchor=south, align=center] at (axis cs:-0.66,0.52)
    {high noise:\\ (A5) fails};
  \draw[dashed] (axis cs:\tzero,0) -- (axis cs:\tzero,\al);
  \draw[dashed, gray] (axis cs:\tstar,0) -- (axis cs:\tstar,\al);
  \fill[red!75!black] (axis cs:\tzero,0.1154) circle (1.6pt);
\end{groupplot}
\end{tikzpicture}}
\caption{Illustration of Assumption (A5), with $\alpha=0.2$ for readability. (a) Densities of the score for cells with $\tilde L=0$ and $\tilde L=1$; the shaded region is the selection $\hat\pi_\mathrm{noisy}(x)\ge t_0$. (b) Proportion of noisy nulls as a function of the cutoff, for low and high noise.}
\label{fig:a5}
\end{figure}
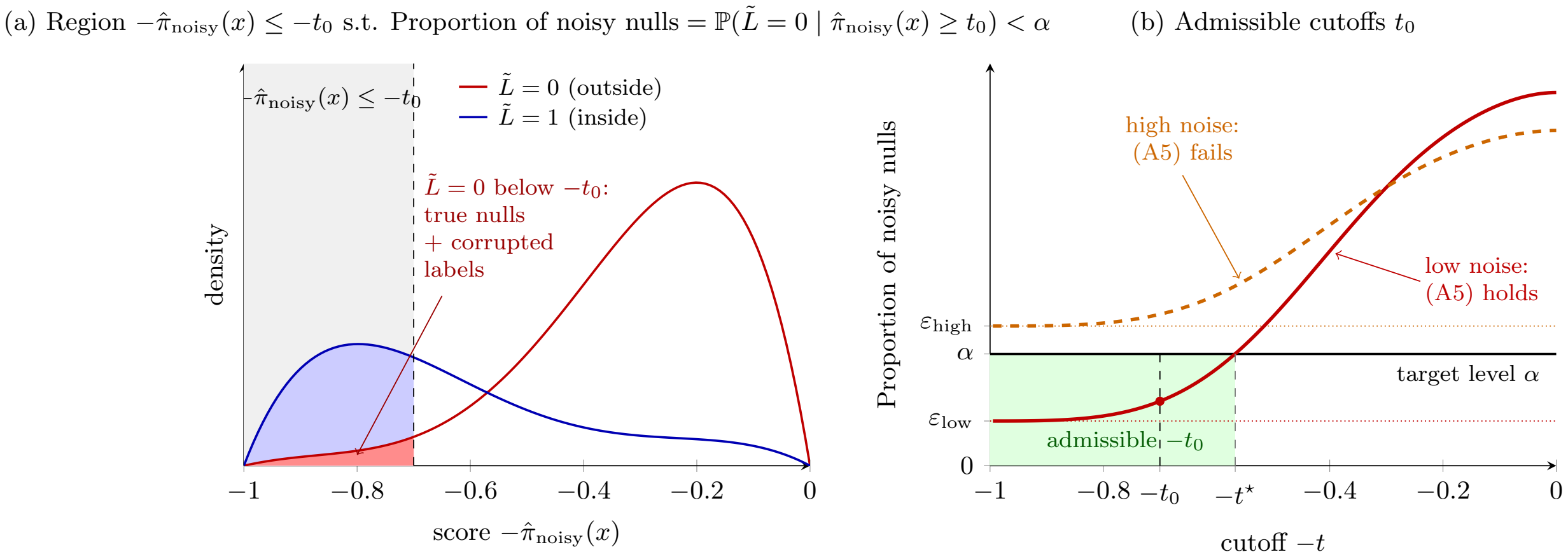
(A5) requires a cutoff $t_0$ such that the cells with $\hat\pi_\mathrm{noisy}(X)\ge t_0$ have positive probability and a proportion of noisy nulls, $\mathbb P(\tilde L=0\mid \hat\pi_\mathrm{noisy}(X)\ge t_0)$, below $\alpha$. In Figure~\ref{fig:a5}(a), this proportion is the red area divided by the total (red and blue) area within the shaded region. Figure~\ref{fig:a5}(b) shows it as a function of the cutoff; the loosest admissible cutoff, $-t^\star$, is where the curve crosses $\alpha$. The curve cannot fall below the noise level among the selected cells (dotted lines in Figure~\ref{fig:a5}(b)): even a perfect noisy-label classifier cannot remove cells whose labels were flipped. (A5) therefore fails when this noise floor is at least $\alpha$, or when the classifier ranks too many true nulls among its top cells.

(A5) should not be confused with Equation~\eqref{fact:jc}. The latter is a property of the procedure: the BH selection controls $\FDR_{\mathrm{noisy}}$ at level $\alpha$, whatever the data. (A5), in contrast, does not involve BH. It is a condition on the data and the noisy-label classifier, ensuring that a sufficiently clean group of cells exists, so that the selection is non-empty with high probability as $n'$ and $m$ grow.

\end{document}